\documentclass[acmtog,nonacm,balance=false]{acmart}

\acmJournal{TOG}

\usepackage{xcolor}
\usepackage{tabularx}
\usepackage{siunitx}
\usepackage{xspace}
\usepackage{tikz}
\usepackage{graphicx}
\usepackage{booktabs}
\usepackage{subcaption}
\usepackage{float}
\usepackage{pgfplots}
\usepackage[ruled]{algorithm2e}

\usetikzlibrary{arrows.meta,calc,shadows}

\pgfplotsset{compat=1.18}

\SetAlFnt{\small}
\SetAlCapFnt{\small}
\SetAlCapNameFnt{\small}
\SetAlCapHSkip{0pt}

\newcommand{\embodydataset}{\textsc{Embody 3D dataset}\xspace}
\newcommand{\secref}[1]{Section~\ref{#1}}
\newcommand{\figref}[1]{Figure~\ref{#1}}
\newcommand{\tableref}[1]{Table~\ref{#1}}
\newcommand{\appref}[1]{Appendix~\ref{#1}}
\newcommand{\algref}[1]{Algorithm~\ref{#1}}

\newcommand{\firstbest}[1]{\textbf{#1}}
\newcommand{\secondbest}[1]{\underline{#1}}
\newcommand{\thirdbest}[1]{#1\textsuperscript{\dag}}

\authorsaddresses{}

\renewcommand\affiliation[2][]{}
\makeatletter
\g@addto@macro\@authorfont{\let\MakeUppercase\@firstofone\hyphenpenalty=10000\exhyphenpenalty=10000\relax}
\patchcmd{\@mkauthors@i}{\@typeset@author@line
   \par\medskip}
  {\@typeset@author@line\par\smallskip\noindent{\@affiliationfont\itshape Meta}\par
   \noindent{\@affiliationfont\bfseries Project Website:}~\href{https://vasuagrawal.com/p/ierica}{\textcolor{ACMDarkBlue}{\fontsize{10pt}{\baselineskip}\ttfamily\selectfont https://vasuagrawal.com/p/ierica}}\par\smallskip}{}{\PatchFailed}
\def\@mkteasers{%
  \ifx\@teaserfigures\@empty\else
    \def\@teaser##1{\par\medskip\bgroup
      \captionsetup{type=figure}##1\egroup\par}
    \global\setbox\mktitle@bx=\vbox{\noindent\unvbox\mktitle@bx\par
      \noindent\@Description@presentfalse
      \@teaserfigures\par\if@Description@present\else
         \global\@undescribed@imagestrue
         \ClassWarning{\@classname}{A possible image without
           description}\fi
    \smallskip}%
  \fi}
\makeatother

\begin{document}
\title{\textbf{I, ERICA}: \textbf{I}ntelligent \textbf{E}mbodied \textbf{R}eal-time \textbf{I}nteractive \textbf{C}odec \textbf{A}gents}

\author{Vasu Agrawal}
\email{vasuagrawal@meta.com}
\orcid{0000-0003-3077-1212}
\affiliation{%
  \institution{Meta Reality Labs}
  \city{Pittsburgh}
  \state{PA}
  \country{USA}
}

\author{Akshay Venkatesh}
\email{akshayv347@meta.com}
\orcid{0009-0006-1010-6476}
\affiliation{%
  \institution{Meta Reality Labs}
  \city{Pittsburgh}
  \state{PA}
  \country{USA}
}

\author{Wei Mao}
\email{weimao@meta.com}
\orcid{0000-0002-8876-8983}
\affiliation{%
  \institution{Meta Reality Labs}
  \city{Pittsburgh}
  \state{PA}
  \country{USA}
}

\author{Yu Han}
\email{vickyhan@meta.com}
\orcid{0009-0002-8816-2858}
\affiliation{%
  \institution{Meta Reality Labs}
  \city{New York}
  \state{NY}
  \country{USA}
}

\author{Filip Mari\'c}
\email{filipmrc@meta.com}
\orcid{0000-0002-4171-8006}
\affiliation{%
  \institution{Meta Reality Labs}
  \city{Sausalito}
  \state{CA}
  \country{USA}
}

\author{Zhang Chen}
\email{zhangchen8@meta.com}
\orcid{0000-0001-8582-1024}
\affiliation{%
  \institution{Meta Reality Labs}
  \city{Pittsburgh}
  \state{PA}
  \country{USA}
}

\author{Christopher Klaiber}
\email{crk@meta.com}
\orcid{0009-0000-2247-4758}
\affiliation{%
  \institution{Meta Reality Labs}
  \city{Menlo Park}
  \state{CA}
  \country{USA}
}

\author{Christopher D. Twigg}
\email{cdtwigg@meta.com}
\orcid{0000-0003-3778-2520}
\affiliation{%
  \institution{Meta Reality Labs}
  \city{Sausalito}
  \state{CA}
  \country{USA}
}

\author{Dejan Markovic}
\email{dejanmarkovic@meta.com}
\orcid{0000-0003-3981-424X}
\affiliation{%
  \institution{Meta Reality Labs}
  \city{Pittsburgh}
  \state{PA}
  \country{USA}
}

\author{Lezi Wang}
\email{wanglezi@meta.com}
\orcid{0000-0003-1641-5174}
\affiliation{%
  \institution{Meta Reality Labs}
  \city{Redmond}
  \state{WA}
  \country{USA}
}

\author{Amy Zhao}
\email{xamyzhao@meta.com}
\orcid{0000-0002-7804-1350}
\affiliation{%
  \institution{Meta Reality Labs}
  \city{Redmond}
  \state{WA}
  \country{USA}
}

\author{Abhay Mittal}
\email{abhayml@meta.com}
\orcid{0000-0002-4904-3162}
\affiliation{%
  \institution{Meta Reality Labs}
  \city{Redmond}
  \state{WA}
  \country{USA}
}

\author{Richard Yue}
\email{richardyue@meta.com}
\orcid{0009-0009-4135-5629}
\affiliation{%
  \institution{Meta Reality Labs}
  \city{San Jose}
  \state{CA}
  \country{USA}
}

\author{Jake Sandakly}
\email{jasandakly@meta.com}
\orcid{0009-0000-6565-4118}
\affiliation{%
  \institution{Meta Reality Labs}
  \city{Pittsburgh}
  \state{PA}
  \country{USA}
}

\author{Jeffrey Lynn}
\email{jmlynn@meta.com}
\orcid{0009-0004-7051-272X}
\affiliation{%
  \institution{Meta Reality Labs}
  \city{Longmeadow}
  \state{MA}
  \country{USA}
}

\author{Cheng-hsin Wuu}
\email{ecwuu@meta.com}
\orcid{0009-0003-3697-2514}
\affiliation{%
  \institution{Meta Reality Labs}
  \city{Redmond}
  \state{WA}
  \country{USA}
}

\author{Makenzie Meendering}
\email{meendermakenzie@meta.com}
\orcid{0009-0006-0591-3599}
\affiliation{%
  \institution{Meta Reality Labs}
  \city{Pittsburgh}
  \state{PA}
  \country{USA}
}

\author{Casey Fitzgerald}
\email{cbruchwalski@meta.com}
\orcid{0009-0000-6622-0389}
\affiliation{%
  \institution{Meta Reality Labs}
  \city{Pittsburgh}
  \state{PA}
  \country{USA}
}

\author{Yuecheng Li}
\email{yuecheng.li@meta.com}
\orcid{0000-0002-4180-0915}
\affiliation{%
  \institution{Meta Reality Labs}
  \city{Pittsburgh}
  \state{PA}
  \country{USA}
}

\author{Sizhe An}
\email{sizhean@meta.com}
\orcid{0000-0002-9211-4886}
\affiliation{%
  \institution{Meta Reality Labs}
  \city{Redmond}
  \state{WA}
  \country{USA}
}

\author{Fabian Prada}
\email{fabianprada@meta.com}
\orcid{0000-0003-3169-7085}
\affiliation{%
  \institution{Meta Reality Labs}
  \city{Pittsburgh}
  \state{PA}
  \country{USA}
}

\author{Srivathsan Govindarajan}
\email{srivathsang@meta.com}
\orcid{0009-0002-8551-1039}
\affiliation{%
  \institution{Meta Platforms}
  \city{Sunnyvale}
  \state{CA}
  \country{USA}
}

\author{Wojciech Zielonka}
\email{wzielonka@meta.com}
\orcid{0009-0009-6534-8909}
\affiliation{%
  \institution{Meta Reality Labs}
  \city{Pittsburgh}
  \state{PA}
  \country{USA}
}

\author{Chris Konstad}
\email{ckonstad@meta.com}
\orcid{0009-0002-1615-1041}
\affiliation{%
  \institution{Meta Reality Labs}
  \city{San Diego}
  \state{CA}
  \country{USA}
}

\author{Peter Knowles}
\email{pknowles@meta.com}
\orcid{0009-0006-3425-5900}
\affiliation{%
  \institution{Meta Reality Labs}
  \city{Boulder}
  \state{CO}
  \country{USA}
}

\author{Linguang Zhang}
\email{linguang@meta.com}
\orcid{0000-0001-7250-1400}
\affiliation{%
  \institution{Meta Reality Labs}
  \city{Redmond}
  \state{WA}
  \country{USA}
}

\author{Kishore Venkateshan}
\email{kvenkateshan@meta.com}
\orcid{0009-0009-8586-2614}
\affiliation{%
  \institution{Meta Reality Labs}
  \city{Burlingame}
  \state{CA}
  \country{USA}
}

\author{Alexander Richard}
\email{richardalex@meta.com}
\orcid{0009-0000-5173-6438}
\affiliation{%
  \institution{Meta Reality Labs}
  \city{Pittsburgh}
  \state{PA}
  \country{USA}
}

\author{Michael Zollhoefer}
\email{zollhoefer@meta.com}
\orcid{0000-0003-1219-0625}
\affiliation{%
  \institution{Meta Reality Labs}
  \city{Pittsburgh}
  \state{PA}
  \country{USA}
}

\renewcommand\shortauthors{Agrawal et al.}
\begin{abstract}
Spoken dialogue models now hold fluent real-time conversations, yet remain largely voices or flat-screen portraits that cannot share a user's 3D space or reorient as they move. We present \textbf{I, ERICA}, an end-to-end system for photorealistic, full-body \emph{Codec Agents} that share a VR user's 3D space, converse live with expression and gesture, respond to user position, and stream \qty{120}{\hertz} stereo views to a standalone headset. Bridging data rates from \qty{12.5}{\hertz} audio chunks, through \qty{25}{\hertz} and \qty{30}{\hertz} face and body motion, to \qty{120}{\hertz} rendering requires co-designing models and systems so all modalities stay synchronized. An engineered full-duplex audio engine pairs VAD, ASR, and an LLM with a streaming TTS model whose continuous-latent diffusion head and self-training halve real-time factor ($0.23$ vs.\ $0.46$ on H200) while improving automatic quality. Downstream, a single-step GAN generates five-frame blocks aligning \qty{25}{\hertz} face synthesis with \qty{30}{\hertz} playback, an autoregressive flow-matching body model learns user-relative heading and head-direction targets from single-person captures, and a \num{256}k-Gaussian Codec Avatar decoder uses \qty{1}{\percent}-weighted synthetic portraits for unseen expressions, rendered with frontal-cone inverse kinematics over OpenXR. Benchmarks show top shared-code lip sync ($0.906$ Sync Score) and higher lip-closure F1 ($0.771$ vs.\ $0.697$). In a 20-participant VR study, a majority ranked the full system first, significantly outranking audio-only and fixed-body baselines while highlighting \qty{1.6}{\second} median latency and naturalness as open challenges.
\end{abstract}

\begin{teaserfigure}
    \captionsetup{skip=2pt}
    \input{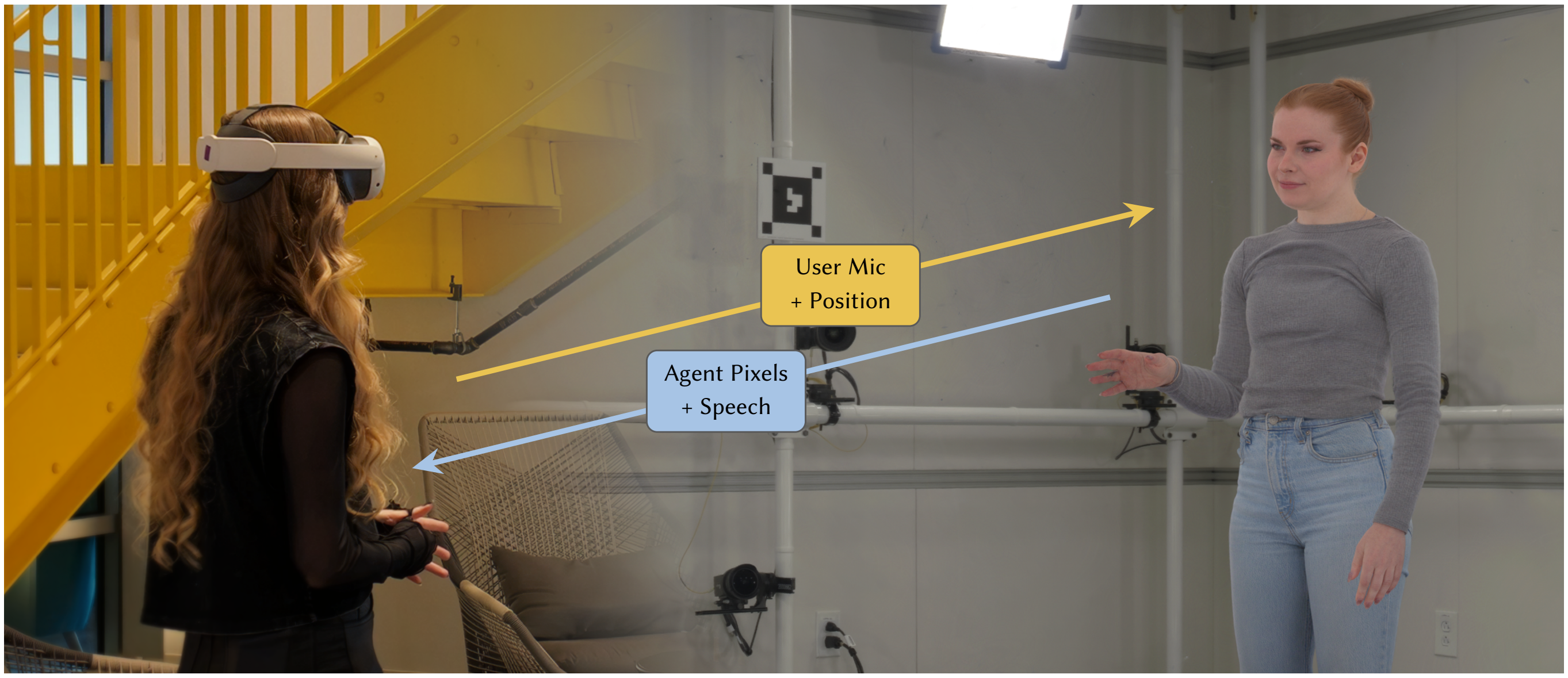}
    \caption{A user (left) interacting with a Codec Agent (right), through a VR headset. Our engineered full-duplex agent pipeline receives user microphone and position input and generates agent pixels (stereo VR renderings) and speech in real-time via cloud servers. The agent can hold open-ended spoken conversations and is proxemics-aware, able to respond to user position and orient toward the user as they navigate a virtual environment.}
    \label{fig:teaser}
 \end{teaserfigure}

\maketitle

\section{Introduction}
Face-to-face conversation engages the whole body: alongside words and prosody, people exchange facial expressions, hand gestures, head turns, gaze, and interpersonal spacing~\cite{mcneill1992hand,kendon1967gaze,hall1966hiddendimension}. Although spoken dialogue models can now converse fluently in real-time~\cite{defossez2024moshi,sesame2025app}, most AI assistants remain disembodied voices or 2D characters confined to a flat display~\cite{xu2024vasa1,mughal2026miburi}. Viewing geometry on a flat screen causes the Mona Lisa effect~\cite{almoubayed2012monalisa}: a face appears directed at every viewer rather than orienting mutually as a user moves. Immersive VR instead places user and agent in a shared 3D space, letting users walk freely, regulate distance~\cite{bailenson2003interpersonal}, and feel stronger presence with an embodied partner~\cite{bailenson2005copresence,kim2018digitalassistant}.

\begin{figure*}[t]
    \input{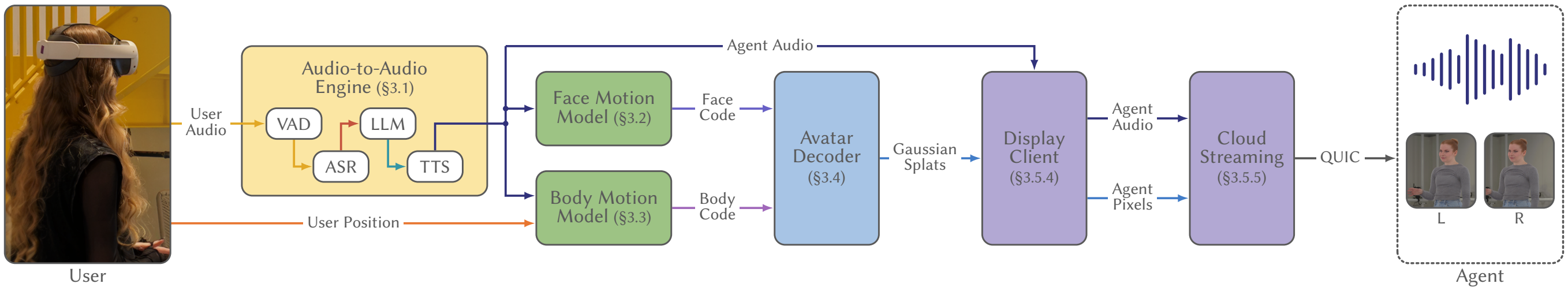}
    \caption{High-level depiction of the end-to-end pipeline. The user's microphone audio and position stream to a cloud server, where an audio-to-audio engine creates the agent's speech response. Audio-driven face and body motion models generate face codes and proxemics-aware body codes, which a full-body avatar decoder turns into posed Gaussians. A display client splats the Gaussians, composites them with an environment rendering, and streams agent pixels and audio to the headset. The pipeline is engineered full-duplex and runs in real-time, with \qty{30}{\hertz} motion and \qty{120}{\hertz} rendering~(details in \figref{fig:codec-agent-server-pipeline}).}
    \label{fig:system-overview}
\end{figure*}

We call an AI embodied by a photorealistic, full-body Codec Avatar~\cite{Lombardi21mvp,wang2025relightable} a \emph{Codec Agent} (\figref{fig:teaser}). Building one live is both a modeling and systems challenge: speech, face, and body motion must run causally with bounded lookahead, bridge data rates from \qty{12.5}{\hertz} audio chunks through \qty{25}{\hertz} and \qty{30}{\hertz} face and body motion to \qty{120}{\hertz} stereo rendering, react to interruption and movement, and stream to a headset. SARAH~\cite{ng2026sarahspatiallyawarerealtime} shows spatially aware motion and live VR with off-the-shelf speech, while MIBURI~\cite{mughal2026miburi} couples real-time dialogue with causal face and gesture synthesis on a 2D display without 3D user tracking. We co-design speech, face and proxemic body generation, avatar decoding, and stereo delivery in one live system (\figref{fig:system-overview}).

Live interaction shapes each stage. An engineered full-duplex audio engine pairs VAD, ASR, and an LLM with a streaming TTS model replacing sequential acoustic-token decoding~\cite{sesame2025csm} with a continuous-latent diffusion head and self-training, emitting \qty{80}{\milli\second} frames with explicit silence and barge-in truncation. A single-step GAN generates five-frame facial blocks to align \qty{25}{\hertz} synthesis with \qty{30}{\hertz} playback while gaining intra-block lookahead, and an autoregressive flow-matching body model pairs a learned silence token with self-supervised future heading and head-direction targets from single-person captures. A \num{256}k-Gaussian avatar decoder combines a baked appearance latent with \qty{1}{\percent}-weighted synthetic portraits, rendered with frontal-cone inverse kinematics (IK) and streamed at \qty{120}{\hertz} over OpenXR. Our contributions are:
{\setlength{\leftmargini}{1.8em}
\begin{itemize}
    \item A live pipeline from speech and 3D pose to photorealistic, full-body \qty{120}{\hertz} stereo VR on a standalone headset.
    \item Co-designed diffusion TTS, block-causal face synthesis, proxemic body motion, and synthetic-augmented avatar decoding.
    \item Component benchmarks, a response-latency breakdown, and a six-condition VR study of spatial embodiment.
\end{itemize}}%

\section{Related Work}

Several recent surveys cover adjacent ground. The state-of-the-art report on building digital humans~\cite{zielonka2026star} reviews avatar representations and priors in depth, and we encourage the reader to consult it alongside surveys on morphable face models~\cite{Egger20203d}, controllable video generation~\cite{Ma2025diff_star}, diffusion for visual computing~\cite{po2024state}, monocular face reconstruction and tracking~\cite{Zollhofer2018state,Morales2021survey}, non-rigid 3D reconstruction~\cite{Tretschk2023dense}, neural rendering~\cite{Tewari2020state,Tewari2022advances}, and 3D human avatar modeling~\cite{wang2024survey,gu20253d}. Below we focus on work most directly related to our system, following the order of our pipeline from speech through motion to rendering and delivery.

\subsection{Spoken Dialogue and Speech Synthesis}

Neural speech synthesis builds on diffusion sampling~\cite{ho2020denoising}, generative audio modeling~\cite{borsos2022audiolm}, and zero-shot neural codec TTS~\cite{wang2023valle}, including minimal-supervision variants~\cite{kharitonov2023spear}. Streaming generation uses delayed-stream sequence modeling in Kyutai TTS~\cite{zeghidour2025streaming}; conversational speech models such as CSM~\cite{sesame2025csm} generate multi-turn conversational speech, with LLM-based zero-shot streaming TTS~\cite{lyu2025build} and Voxtral TTS~\cite{liu2026voxtral} as recent synthesis backbones. Autoregressive codec language models edit and continue speech through token rearrangement~\cite{peng2024voicecraft}, while continuous-latent variants remove discrete tokens entirely: MELLE regresses continuous mel frames without vector quantization~\cite{meng2025melle}, DiTAR pairs an autoregressive backbone with a diffusion transformer head over continuous tokens~\cite{jia2025ditar}, and KALL-E predicts next-distribution targets from Flow-VAE latents~\cite{xia2026kalle}.

Full-duplex speech models dispense with explicit turn-taking by modeling user and agent audio streams jointly. The first textless two-channel spoken dialogue model~\cite{nguyen2023dgslm} showed both the promise and the limits of this approach. Moshi~\cite{defossez2024moshi} reaches about \qty{200}{\milli\second} latency with a single speech-text model; Full-Duplex-Bench~\cite{lin2025fullduplexbench} evaluates pause handling, backchanneling, turn-taking, and interruption, while PersonaPlex~\cite{roy2026personaplexvoicerolecontrol} fine-tunes Moshi for role and voice control and MoshiRAG~\cite{chien2026moshirag} adds asynchronous knowledge retrieval. These systems are audio-only. Cascaded pipelines instead compose automatic speech recognition (ASR)~\cite{radford2023robust}, large language model (LLM)~\cite{grattafiori2024llama3}, and TTS modules, with voice activity detection (VAD)~\cite{silero2024vad} marking turn boundaries. %
We use such a cascaded pipeline with server-side turn-taking, %
which keeps components swappable, and must keep the synthesized face and body consistent with interrupted speech.

\subsection{Audio-Driven Facial Animation}

Audio-driven methods span parametric expressiveness and controllable dynamics~\cite{danecek2023emote,peng2023emotalk,Ding2026subtletalk}, 2D portraits~\cite{zhou2020makeittalk} including expert lip-sync models~\cite{prajwal2020wav2lip} and real-time single-image synthesis~\cite{xu2024vasa1}, mesh prediction~\cite{karras2017audio,richard2021meshtalk,fan2022faceformer,xing2023codetalker}, dynamic NeRFs~\cite{guo2021ad,ye2023geneface}, and Gaussian heads~\cite{aneja2024gaussianspeech}, scaling to full-human animation~\cite{lin2025omnihuman1}. Recent work generalizes across characters and identities via video generation models~\cite{Yun2026anytalk} and universal Gaussian avatars~\cite{teotia2025audiodrivenuniversalgaussianhead}; linguistic conditioning guides lip articulation~\cite{Zheng2026audioface}, while stylistic synthesis adds 3D head-pose generation~\cite{sun2024diffposetalk} and personalized memory-guided animation~\cite{kim2025memtalk}. Dyadic behavior spans non-deterministic listeners~\cite{Ng2022learninglisten}, steerable avatars~\cite{Teotia2026steer}, and full co-located conversations from audio~\cite{Shan2026talktogether}. Closest to ours,~\cite{richard2021audiogaze} was the first to animate photorealistic Codec Avatar faces in real-time from audio and/or gaze; autoregressive models stream motion step by step~\cite{chu2025artalk} up to causal, zero-lookahead synthesis~\cite{chu2026fallingwater}, while single-pass generators map audio to motion without iterative sampling~\cite{han2026nodistillation}. Our face model builds on the latter (\secref{sec:facemotion}).

\subsection{Conversational Body Motion}

\paragraph{Diffusion Models}
Diffusion transformers (DiTs)~\cite{dit2023}, together with adaptive normalization conditioning~\cite{perez2018film}, flow-matching objectives~\cite{flowmatching2023}, and classifier-free guidance~\cite{cfg2022}, are widely used for conditional motion synthesis. MDM~\cite{tevet2023human} uses a transformer denoiser to generate text-conditioned motion clips.

\paragraph{Autoregressive Models}
AMDM~\cite{shi2024amdm} generates motion in an autoregressive loop using a fully connected denoiser. CLoSD~\cite{tevet2025closd} uses an autoregressive diffusion model as a planner for a physics-based controller. %
PRIMAL~\cite{primal2025} is an autoregressive DiT that generates motion in chunks and remains stable over long horizons. These models can generate parameters of human rigs such as MHR~\cite{MHR:2025}.

\paragraph{Audio-conditioned Gesture Synthesis}
Co-speech gesture generation has been studied extensively~\cite{nyatsanga2023}, supported by datasets such as BEAT2~\cite{emage:cvpr:2024}, Seamless Interaction~\cite{seamless2025}, and Embody 3D~\cite{mclean2025embody3dlargescalemultimodal}, and by standardized evaluation through the GENEA Challenge~\cite{kucherenko2024genea}. Offline approaches include adversarial models~\cite{ikhsanul2021}, hybrid vector-quantized and diffusion models~\cite{Ng2024audio}, co-speech gesture video reenactment~\cite{liu2025tango}, and diffusion transformers~\cite{jiang2026smoothsync}. In contrast, MIBURI~\cite{mughal2026miburi} and LiveGesture~\cite{Saleem_2026_CVPR} use causal architectures to generate motion online. Our model instead conditions on streaming speech and the user's position to synthesize motion in real-time chunks.

\paragraph{Proxemics Conditioning}
Conversational spacing follows proxemic norms~\cite{hall1966hiddendimension}, which transfer to virtual humans~\cite{bailenson2003interpersonal} and approaching characters~\cite{llobera2010proxemics}; gaze also modulates interpersonal distance~\cite{mumm2011proxemics}. WANDR~\cite{diomataris2024wandr} uses a conditional VAE to direct a character to reach a target wrist location.

\subsection{Photorealistic Avatar Decoders}

Codec Avatars learn photorealistic, drivable appearance models from multi-view captures, using volumetric primitives~\cite{Lombardi21mvp}, compact decoders for mobile VR~\cite{Ma2021pica}, full-body models aware of their driving signals~\cite{Bagautdinov2021driving}, texel-aligned drivable volumetric avatars~\cite{Remelli2022drivable}, and universal priors personalized from a phone scan~\cite{cao2022authentic}, now scaled to large pretraining corpora~\cite{Li2026largescalecodec}. Dynamic humans are modeled with structured neural representations~\cite{peng2021neural}, trained on captures such as Multiface~\cite{Wuu2022multiface} and Codec Avatar Studio~\cite{Martinez2024codec}, and as drivable 3D Gaussian avatars~\cite{Zielonka2023d3ga}.

Recent methods represent heads~\cite{Saito2024relightable,Qian2024gaussianavatars} and full bodies~\cite{wang2025relightable} with 3D Gaussians~\cite{kerbl20233d}, including structure-persistent talking heads~\cite{li2024talkinggaussian}, avatars driven by neural parametric head models~\cite{giebenhain2024npga}, generalizable GAN-based heads~\cite{kirschstein2024gghead}, and autoregressive appearance prediction over Gaussian primitives~\cite{steiner2026appearance}. Monocular 4D facial avatars can be reconstructed with dynamic NeRFs~\cite{gafni2021nerface,hong2022headnerf} or neural mesh models~\cite{Grassal2022nha}, built within minutes as volumetric~\cite{zielonka2022insta} or surface-embedded Gaussian~\cite{Xiang2024flashavatar} heads, spanned as Gaussian eigen-models and large generalizable priors~\cite{zielonka2024gem,he2025lam,Xheng2024headgap}, personalized few-shot from synthetic priors and casual captures~\cite{Buehler2024cafca,zielonka2025synshot}, or animated one-shot as 2D neural portraits~\cite{Drobyshev22MP}. Our decoder (\secref{sec:decoder}) is driven by codes synthesized online by upstream motion models under a fixed VR frame budget.

\subsection{Real-Time Embodied Conversational Agents}

SARAH~\cite{ng2026sarahspatiallyawarerealtime} generates spatially aware full-body motion for conversational agents in real-time and demonstrates photorealistic live VR, using off-the-shelf dialogue and speech synthesis. Closest to our setting, MIBURI~\cite{mughal2026miburi} causally generates full-body gestures and facial expressions synchronized with real-time spoken dialogue, conditioned on a full-duplex speech model. Auto-CARD~\cite{fu2023autocard} drives a single Codec Avatar in real-time from on-device sensors under a mobile compute budget. Social signal prediction for triadic interaction~\cite{joo2019social}, LLM-guided dyadic nonverbal behavior~\cite{zhang2025socialagent}, language-modeled human motion~\cite{jiang2023motiongpt}, %
and end-to-end dyadic pose forecasting~\cite{ahuja2019react} each address parts of the problem. Our system also couples an engineered full-duplex dialogue pipeline with two motion models and a photorealistic full-body avatar decoder and stereo cloud delivery under a shared real-time clock.

\subsection{Remote Rendering and XR Streaming}

Earlier work traces a VR frame through the display pipeline~\cite{zhang2021vrframe}, and real-time multi-GPU rendering targets Codec Avatars directly~\cite{agrawal2025gtc}. Remote embodiment adds a real-time transport problem: the host predicts head pose for display time~\cite{lavalle2013prediction}, corrects residual motion with headset-side asynchronous timewarp~\cite{antonov2015timewarp}, and ships stereo views efficiently with multiview coding~\cite{tech2016mvhevc} and distortion-aware resampling~\cite{aksoy2019link}.

\subsection{Evaluating Embodied Agents}

Turing's imitation game~\cite{turing1950computing} judges a machine by whether it can pass for a human in text-only conversation; we discuss a face-to-face version of this test as future work (\secref{sec:limitations}). The uncanny valley~\cite{mori2012uncanny} predicts that near-human agents can provoke aversion when they fall short of true human likeness, and avatar realism measurably shapes how users perceive a virtual other~\cite{latoschik2017avatarrealism}. Social presence was introduced to compare how well communication media convey the other person relative to a face-to-face meeting~\cite{short1976social}, and later work separates it from co-presence, the sense of being in the same place as the other~\cite{biocca2003robust,nowak2003agency}. Both depend on an embodied agent's appearance and behavior~\cite{bailenson2005copresence,oh2018socialpresence}. Our user study keeps the avatar fixed, varies how much of the agent is shown and how it moves, and asks users to rate (\tableref{tab:results:intro:mean}) and rank (\tableref{tab:results:intro:irv}) each version.

\section{Method}

We describe our end-to-end Codec Agent system below. \figref{fig:system-overview} provides a high-level overview of how the major components fit together, and \figref{fig:codec-agent-server-pipeline} details the low-level pipeline.

\subsection{Audio-to-Audio Engine}
\label{sec:audio-audio}

\begin{figure}[!ht]
    \centering
    \resizebox{\linewidth}{!}{\begingroup\endlinechar=-1 %
\newcommand{\ModuleHeight}{\TokenSize}
\newcommand{\InputY}{0.734}
\newcommand{\LatentY}{0.841}
\newcommand{\ProjectionY}{1.741}
\newcommand{\BackboneY}{2.641}
\newcommand{\SemanticY}{3.541}
\newcommand{\HeadY}{4.441}
\newcommand{\AcousticY}{5.341}

\newcommand{\LatentPitch}{0.94}
\newcommand{\TokenSize}{6.4mm}
\newcommand{\TextTokenGap}{1.5bp}
\newcommand{\TextLatentGap}{0.93mm}
\newcommand{\TextTokenFont}{\fontsize{5.5pt}{6pt}\selectfont}
\newcommand{\MimiWidth}{36bp}

\newcommand{\LegendKey}[3]{%
  \node[#1, minimum size=4.2mm] at (0.41,#2) {};
  \node[anchor=west, inner sep=0pt] at (0.77,#2) {#3};
}
\newcommand{\DiffusionFrame}[2]{%
  \node[semantic] (semout#1) at (#2 |- semanticLevel) {#1};
  \node[acoustic] (acout#1) at (#2 |- acousticLevel) {#1};
  \draw[flow] (backbone.north -| semout#1) -- (semout#1.south);
  \draw[flow] (semout#1.north) -- (diff.south -| semout#1);
  \draw[flow] (diff.north -| acout#1) -- (acout#1.south);
}
\newcommand{\TextToken}[3]{%
  \node[texttoken] (#1) at (#2,\InputY) {#3};
}
\newcommand{\TextTokenAfter}[3]{%
  \node[texttoken, anchor=west] (#1) at ($(#2.east)+(\TextTokenGap,0)$) {#3};
}
\newcommand{\TextTokenAfterLatent}[3]{%
  \node[texttoken, anchor=west] (#1)
      at ($(a#2.east |- inputBaseline)+(\TextLatentGap,0)$) {#3};
}
\newcommand{\LatentPair}[2]{%
  \node[semantic] (s#1) at (#2 |- latentLevel) {};
  \node[acoustic] (a#1) at ($(s#1.center)+(4.31bp,-8.84bp)$) {#1};
  \node[anchor=base east, inner sep=0pt] at ($(s#1.center)+(-5.82bp,-13.37bp)$) {$+$};
}
\newcommand{\Projection}[4]{%
  \coordinate (#1Mid) at ($(s#2.center)!0.5!(s#3.center)$);
  \path let \p1=(s#2.center), \p2=(s#3.center) in
    node[module, fill=figProjection, minimum width=\x2-\x1+\TokenSize+5bp]
        (#1) at (#1Mid |- projectionLevel) {Linear};
  \foreach \n in {#4}{
    \draw[flow] (s\n.north) -- (#1.south -| s\n);
    \draw[flow] (#1.north -| s\n) -- (backbone.south -| s\n);
  }
}
\newcommand{\FeedText}[1]{%
  \coordinate (feedMid) at (#1 |- projectionLevel);
  \path[draw=figOutline, fill=white, line width=0.55pt, line join=miter]
    ($(feedMid)+(-5bp,-0.5*\ModuleHeight)$) --
    ($(feedMid)+(-5bp,0.5*\ModuleHeight-7.5bp)$) --
    ($(feedMid)+(-10bp,0.5*\ModuleHeight-7.5bp)$) --
    ($(feedMid)+(0,0.5*\ModuleHeight)$) --
    ($(feedMid)+(10bp,0.5*\ModuleHeight-7.5bp)$) --
    ($(feedMid)+(5bp,0.5*\ModuleHeight-7.5bp)$) --
    ($(feedMid)+(5bp,-0.5*\ModuleHeight)$) -- cycle;
}

\definecolor{figSemantic}{RGB}{139,125,190}
\definecolor{figAcoustic}{RGB}{178,168,211}
\definecolor{figTextToken}{RGB}{234,196,82}
\definecolor{figEndOfSpeech}{RGB}{84,128,140}
\definecolor{figBackbone}{RGB}{251,230,163}
\definecolor{figProjection}{RGB}{167,196,229}
\definecolor{figDiffusion}{RGB}{157,195,132}
\definecolor{figLinearHead}{RGB}{209,109,106}
\definecolor{figOutline}{RGB}{89,89,89}
\definecolor{figWaveform}{RGB}{49,50,123}

\providecommand{\TTSShadowOpacity}{0.06}

\begin{tikzpicture}[
    x=1cm,
    y=1cm,
    font=\sffamily\scriptsize,
    text=figOutline,
    line cap=round,
    line join=round,
    flow/.style={draw=figOutline, line width=0.55pt, shorten >=1bp,
                 -{Latex[length=4.37bp,width=2.94bp]}},
    shadow layer/.style={preaction={transform canvas={shift={(0.45bp,-0.65bp)}},
                         fill=black, draw=black, line width=#1,
                         opacity=\TTSShadowOpacity}},
    soft shadow/.style={shadow layer=2.2bp, shadow layer=1.4bp, shadow layer=0.7bp,
                        shadow layer=0bp},
    token/.style={rounded corners=1.2mm, minimum size=\TokenSize, inner sep=0pt, outer sep=0pt,
                  text height=1.45ex, text depth=0.25ex, soft shadow},
    semantic/.style={token, fill=figSemantic},
    acoustic/.style={token, fill=figAcoustic},
    texttoken/.style={token, fill=figTextToken, font=\sffamily\TextTokenFont},
    eos/.style={token, fill=figEndOfSpeech},
    module/.style={draw=figOutline, line width=0.55pt, rounded corners=1.2mm,
                   minimum height=\ModuleHeight,
                   align=center, inner xsep=2mm, text height=1.45ex, text depth=0.25ex},
]
\coordinate (inputBaseline) at (0,\InputY);
\coordinate (latentLevel) at (0,\LatentY);
\coordinate (projectionLevel) at (0,\ProjectionY);
\coordinate (backboneLevel) at (0,\BackboneY);
\coordinate (semanticLevel) at (0,\SemanticY);
\coordinate (headLevel) at (0,\HeadY);
\coordinate (acousticLevel) at (0,\AcousticY);

\TextToken{hi}{0.32}{Hi,}
\TextTokenAfter{roy}{hi}{Roy.}
\coordinate (col1) at ($(roy.center)+(\LatentPitch,0)$);
\coordinate (col2) at ($(col1)+(\LatentPitch,0)$);
\LatentPair{1}{col1}
\LatentPair{2}{col2}
\TextTokenAfterLatent{im}{2}{I’m}
\TextTokenAfter{erica}{im}{Erica,}
\TextTokenAfter{a}{erica}{a}
\TextTokenAfter{codec}{a}{Codec}
\TextTokenAfter{agent}{codec}{Agent.}
\coordinate (col3) at ($(agent.center)+(\LatentPitch,0)$);
\coordinate (col4) at ($(col3)+(\LatentPitch,0)$);
\coordinate (col5) at ($(col4)+(\LatentPitch,0)$);
\LatentPair{3}{col3}
\LatentPair{4}{col4}
\LatentPair{5}{col5}

\coordinate (backboneCenter) at ($(hi.west)!0.5!(a5.east)$);
\path let \p1=(hi.west), \p2=(a5.east) in
  node[module, fill=figBackbone, minimum width=\x2-\x1,
       font=\sffamily\small] (backbone) at (backboneCenter |- backboneLevel)
       {Semantic backbone};

\Projection{inproj12}{1}{2}{1,2}
\Projection{inproj345}{3}{5}{3,4,5}

\coordinate (greetingFeed) at ($(hi.north)!0.5!(roy.north)$);
\coordinate (introFeed) at ($(im.north)!0.5!(agent.north)$);
\foreach \nodeName in {greetingFeed, introFeed}{\FeedText{\nodeName}}

\coordinate (diffMid) at ($(roy.center)!0.5!(col1)$);
\node[module, fill=figDiffusion, minimum width={\LatentPitch cm+\TokenSize+5bp},
      font=\sffamily\footnotesize]
    (diff) at (diffMid |- headLevel) {Diffusion head};
\DiffusionFrame{1}{roy}
\DiffusionFrame{2}{col1}

\node[draw=figOutline, line width=0.55pt, circle, fill=white, minimum size=12bp,
      inner sep=0pt, font=\footnotesize] (sum) at ($(diff.east)+(0.15+0.21+0.25,0)$) {$+$};
\draw[flow] (acout2.east) -| (sum.north);
\draw[flow] ($(semout2.east)+(0,0.2)$) -| (sum.south);

\coordinate (mimiIn) at ($(sum.center)+(0.51,0)$);
\coordinate (mimiOut) at ($(mimiIn)+(\MimiWidth,0)$);
\draw[draw=figOutline, line width=0.55pt, fill=figProjection, rounded corners=1.2mm]
    ($(mimiIn)+(0,8.4bp)$) -- ($(mimiOut)+(0,13bp)$) --
    ($(mimiOut)+(0,-13bp)$) -- ($(mimiIn)+(0,-8.4bp)$) -- cycle;
\node at ($(mimiIn)!0.5!(mimiOut)+(0.8bp,0)$) {Mimi Dec};
\draw[flow] (sum.east) -- (mimiIn);

\coordinate (waveleft) at ($(mimiOut)+(0.3,0)$);
\draw[flow] (mimiOut) -- ($(waveleft)+(-0.6bp,0)$);
\begin{scope}[shift={(waveleft)}, x=1.4bp, y=0.75bp]
  \foreach [count=\x from 0] \height in {
      2.26, 3.12, 5.67, 8.78, 10.78, 7.37, 19.28, 16.44,
      13.60, 10.49, 8.22, 17.01, 13.89, 10.78, 8.22, 2.56}{
    \draw[figWaveform, line width=0.65pt]
      (\x,{-0.5*\height}) -- (\x,{0.5*\height});
  }
\end{scope}

\coordinate (mimiMid) at ($(mimiIn)!0.5!(mimiOut)$);
\node[module, fill=figLinearHead, minimum width=\MimiWidth, inner xsep=0.5mm]
    (eoshead) at (mimiMid |- semanticLevel) {EoS Linear};
\node[eos, anchor=west] (eosout) at ($(eoshead.east)+(11.73bp,0)$) {};
\draw[flow] (col2 |- backbone.north) |- (eoshead.west);
\draw[flow] (eoshead) -- (eosout);

\path let \p1=($(diff.west)-(backbone.west)$) in
  coordinate (legendTopLeft) at ($(acout1.north -| backbone.east)+(-\x1-0.275pt-3.19cm,0)$);
\begin{scope}[shift={(legendTopLeft)}]
  \draw[figOutline, line width=0.65pt, dash pattern=on 0.65pt off 1pt, rounded corners=1.3mm]
      (0,0) rectangle (3.19,-2.40);
  \LegendKey{semantic}{-0.36}{semantic token/latent}
  \LegendKey{acoustic}{-0.92}{acoustic latent}
  \LegendKey{texttoken}{-1.48}{text token}
  \LegendKey{eos}{-2.04}{end of speech}
\end{scope}

\end{tikzpicture}
\endgroup}
    \caption{Overview of our TTS model. The causal backbone consumes
    interleaved text tokens and projected Mimi latents. Its hidden state and
    predicted semantic latent condition the diffusion head, which generates the
    acoustic residual. Adding the semantic and acoustic components yields the
    Mimi latent decoded to waveform audio.}
    \label{fig:tts-pipeline}
\end{figure}
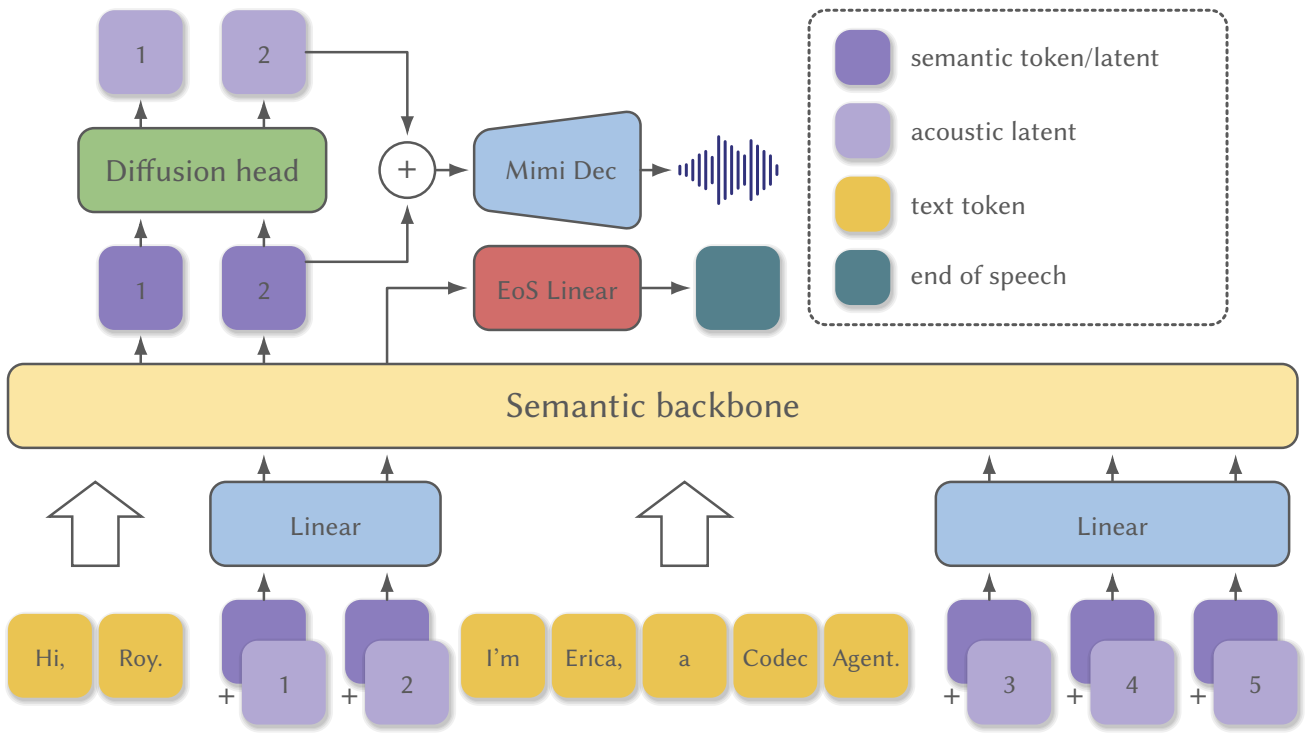

We introduce an engineered full-duplex conversational speech system that wraps a cascade of VAD, ASR, an LLM, and our turn-based TTS model. In the taxonomy of~\cite{chen2025fullduplexsurvey}, it is full-duplex through \textit{engineered} rather than \textit{learned} synchronization: audio streams both ways continuously while the dialogue model inside takes turns.
Our TTS model~(\figref{fig:tts-pipeline}) consists of a Llama-based~\cite{grattafiori2024llama3} backbone and a speech diffusion head. The former auto-regressively predicts the semantic code of each Mimi~\cite{defossez2024moshi} frame while the latter generates the acoustic counterparts. 
To build our engineered full-duplex system, we use an off-the-shelf VAD for flow control over turn taking and interruption, an ASR model for user speech, an LLM for agent responses, and our TTS model.

\subsubsection{TTS Model}

We start from a pretrained CSM-1B \cite{sesame2025csm}, which is fully discrete and consists of two auto-regressive stages. In stage 1, a 1B Llama-based backbone predicts the semantic Mimi code across audio frames providing the coarse, nearly text-aligned speech stream. For stage 2, a separate $\sim$100M parameter causal depth decoder predicts the remaining 31 acoustic codes. Every audio token requires a forward call of a 1B model and 31 forward calls of a 100M model which is inefficient. To address this, we follow recent TTS methods~\cite{liu2026voxtral,jia2025ditar} to replace the depth decoder with a light-weight diffusion head.
We keep the backbone for semantic codes and use a $\sim$33M parameter conditional diffusion head for acoustic latents.
The diffusion head is jointly trained with the backbone via velocity-prediction~\cite{salimans2022progressive} and DDPM sampling~\cite{ho2020denoising}.

For each audio frame $i$, let the full Mimi latent be denoted as $\mathbf{z}_i^{a}$. Let the post-quantization contributions for the semantic and acoustic components for this frame $i$ be denoted by $\mathbf{z}_i^{a,\mathrm{sem}}$ and $\mathbf{z}_i^{a,\mathrm{ac}}$ where
\begin{equation}
\mathbf{z}_i^{a}=\mathbf{z}_i^{a,\mathrm{sem}} + \mathbf{z}_i^{a,\mathrm{ac}}
\end{equation}

Using the ground truth semantic code during training and the shifted causal backbone state $\mathbf{h}_{i-1}$, the diffusion head condition is
\begin{equation}
\mathbf{c}_i = [\mathbf{h}_{i-1};\mathbf{z}_i^{a,\mathrm{sem}}]
\end{equation}

For timestep $t$ and noise $\boldsymbol{\epsilon} \sim\mathcal{N}(\mathbf{0},\mathbf{I})$, the cosine schedule gives
\begin{equation}
\mathbf{z}_{i,t}^{a,\mathrm{ac}} = \alpha_t \mathbf{z}_i^{a,\mathrm{ac}} + \sigma_t \boldsymbol{\epsilon}
\end{equation}
with velocity target
\begin{equation}
\mathbf{v}_{i,t}^{*} = \alpha_t \boldsymbol{\epsilon} - \sigma_t \mathbf{z}_i^{a,\mathrm{ac}}
\end{equation}

The diffusion head $D_\phi$ is trained with
\begin{equation}
\hat{\mathbf{v}}_{i,t} = D_\phi(\mathbf{z}_{i,t}^{a,\mathrm{ac}}, t, \mathbf{c}_i),
\qquad
\mathcal{L}_{\mathrm{diff}} =
    \mathbb{E}_{i,t,\boldsymbol{\epsilon}}
    \left[
        \left\lVert
            \hat{\mathbf{v}}_{i,t} - \mathbf{v}_{i,t}^{*}
        \right\rVert_2^2
    \right]
\end{equation}

We train with 1000 diffusion timesteps and draw four independent noise-timestep pairs per target frame. The condition is dropped with a probability of 0.1 to allow for classifier-free guidance. The complete training objective combines the diffusion loss ($\mathcal{L}_{\mathrm{diff}}$) with next-token cross entropy loss for the semantic token LM head ($\mathcal{L}_{\mathrm{sem}}$) and a speech end of sentence (EOS) classification ($\mathcal{L}_{\mathrm{eos}}$):
\begin{equation}
\mathcal{L} = \mathcal{L}_{\mathrm{diff}} + 
    \lambda_{\mathrm{sem}}\mathcal{L}_{\mathrm{sem}} +
    \lambda_{\mathrm{eos}}\mathcal{L}_{\mathrm{eos}}
\end{equation}

Early in training, we also use a latent alignment loss ($\mathcal{L}_{\mathrm{align}}$):
\begin{equation}
\mathcal{L}_{\mathrm{align}} = \left\lVert P(\mathbf{z}_i^{a}) - \operatorname{sg}\left(\sum_k E_k[q_{i,k}]\right)\right\rVert_2^2
\end{equation}
encouraging the projection ${P}$ to match the sum of discrete Mimi codebook embeddings ($\sum_k E_k[q_{i,k}]$) seen by the pretrained CSM backbone. This stabilizes the switch from discrete tokens to continuous latent feedback and is phased out to allow end-to-end training.

To enable streaming, we train the TTS model to accept chunked text and the previous chunk's audio as backbone inputs. Long ground truth audio is cut into chunks based on VAD and prosody, so that each chunk respects voice activity and linguistic boundaries.

\subsubsection{Self-Training} Unlike prior TTS methods~\cite{liu2026voxtral} that rely on preference-based post-training such as Direct Preference Optimization (DPO), we post-train our model using only ``good'' generations. Specifically, for each training transcript, we sample multiple speech candidates from the trained model and keep only those that score well on our evaluation metrics. We then fine-tune the model on the resulting filtered set. Because each transcript is paired with multiple accepted audio samples, this one-to-many supervision lets the model implicitly learn the distribution of high-quality outputs rather than collapse to a single target.  

\begin{algorithm}[t]
\DontPrintSemicolon
\SetKw{Yield}{yield}
\SetKw{Await}{await}
\SetKw{Spawn}{spawn}
\caption{\texttt{Full-Duplex Conversation API}. Paired user audio-agent response. Silence is returned on absence of LLM reply, allowing for dyadic conversation in \qty{80}{\milli\second} chunks. Silence frames are also returned upon detection of a user interruption, allowing barge-in and listening mode to share the same mechanism}
\label{alg:audio-engine}
\KwIn{\texttt{user\_audio\_24k}: asynchronous stream of \qty{24}{\kilo\hertz} user audio in \qty{10}{\milli\second} chunks}
\KwOut{one \texttt{DyadicAudioFrame} per \qty{80}{\milli\second} boundary}
\texttt{barge\_in\_active} $\leftarrow$ \textsc{false}\;
\Spawn send worker: drain the received user audio to the cascaded ASR-LLM-TTS service

\Spawn drain worker: move ASR-LLM-TTS responses to the caller output queue as \qty{80}{\milli\second} agent response chunks

\ForEach{\textnormal{chunk} $\in$ \texttt{user\_audio\_24k}}{
  append to user history; enqueue for send to the send worker, via a dyadic conversation wrapper that handles transmission cadence\;
  $E \leftarrow$ in-process VAD onsets (detected locally) and VAD events read from the ASR-LLM-TTS engine
  \ForEach{$e \in E$}{
    \uIf{$e$ \textnormal{is} \textsc{speech\_stopped}}{
      record the end-of-utterance anchor
        \tcp*{start of the round-trip measurement}
    }
    \ElseIf{$e$ \textnormal{is} \textsc{speech\_started} \textnormal{and not} \texttt{barge\_in\_active}}{
      $active \leftarrow$ response in flight; $tail \leftarrow$ unplayed audio\;
      \Await truncate ASR-LLM-TTS response\;
      \If{$active$ \textbf{or} $tail$}{
        \texttt{barge\_in\_active} $\leftarrow$ \textsc{true}\;
        zero out unplayed agent audio
      }
    }
  }
  drain agent speech deltas \tcp*{discarded while \texttt{barge\_in\_active}}
  release \texttt{barge\_in\_active} on response completion or buffered-tail release (\appref{app:dyadic-session})\;
  \ForEach{\textnormal{frame} $\in$ \texttt{dcs.emit\_audio\_frames()}}{
    read the agent window at the frame's sample offset\;
    zero-fill it wherever the agent buffer does not reach \tcp*{listening mode}
    \Yield \texttt{DyadicAudioFrame}(agent, user, transcripts)\;
  }
}
\end{algorithm}

\subsubsection{Full-Duplex Conversation System}
\label{sec:audo-to-audio-implementation}
Together with VAD, ASR, and LLM, we make our TTS model an engineered full-duplex conversation system. It is exposed as a web-server with an OpenAI Realtime API-compatible interface (\figref{fig:codec-agent-server-pipeline}) that emulates a dyadic \qty{80}{\milli\second} chunk-wise audio-response interface. As shown in \algref{alg:audio-engine}, our system handles return of silence when there is no LLM response and early in-flight truncation of agent response upon user interruption. The server operates on a user audio stream, where we use VAD to detect user activities such as start/end of a conversation and interruption, which control the flow of the system. In particular, the start of conversation triggers the ASR module to transcribe the user audio online. Once user utterance ends, the LLM uses the current transcription as user query to generate agent response in text, with a system prompt that defines the agent's character (\appref{app:system-prompt}). As the response is generated, the TTS module verbalizes the agent response and streams out the agent audio.
Lastly, whenever the user interrupts, the system stops the current generation, discards stale in-flight responses and starts generating a new response. More implementation details can be found in \appref{app:audio-model}.

\subsection{Face Motion Model}
\label{sec:facemotion}

Audio to facial expression generation is a core component of a virtual agent system. Natural face expression and accurate lip sync are in fact among the most perceptually important and latency constrained parts of the system, as users are very sensitive to uncanny face motion \cite{mitchell2011mismatch} and audio-visual misalignment \cite{vanwassenhove2007temporal}. 
Recent works on this problem have largely focused on diffusion models \cite{sun2024diffposetalk,xu2024vasa1} and flow-based formulations \cite{Ding2026subtletalk}, which require iterative sampling -- tens to hundreds of function evaluations per sequence -- that makes them expensive to deploy in a live system such as ours. Typically, distillation into few-steps or a single-step sampling model is needed, which often leads to a loss of generation quality. 
In this work we directly build a single-step generator rather than distilling an iterative sampler. In particular, our face model is based on \cite{han2026nodistillation}, a GAN model that maps audio to face motion in a single forward pass at \qty{25}{\hertz}. %
Here we describe the high-level approach and focus on changes required to integrate it into the rest of the system at \qty{30}{\hertz} (details in~\cite{han2026nodistillation}).

\subsubsection{Architecture}
The face motion model is a conditional GAN where the generator is a windowed transformer driven by a Gaussian noise sequence and the audio signal, represented by the continuous 512-dimensional Mimi~\cite{defossez2024moshi} encoder features taken before the codec's final stride-2 downsampling convolution and residual vector quantization, which run at \qty{25}{\hertz} rather than the \qty{12.5}{\hertz} token rate. A stack of \emph{acausal} layers first processes the noise with bidirectional attention, shaping it into a temporally coherent motion prior. This costs no input latency: the noise is drawn by the model rather than observed, so future noise is sampled ahead of time, and the finite attention window bounds how far ahead it must be drawn (two layers of radius $64$, \textit{i.e.}, \num{128} frames)~\cite{han2026nodistillation}. The audio features are then injected by a linear projection, and a second, \emph{causal} stack combines the two. That stack has a bounded lookahead of a single frame (\qty{40}{\milli\second}): the prediction for frame $t$ attends to audio only through $t{+}1$, so the model remains streamable.
The generator is supervised by two multi-scale discriminators, one conditioned on the driving audio signal and one judging the motion realism alone.

Unlike the model in~\cite{han2026nodistillation}, which jointly predicts the expression and the agent head pose, our model predicts only a 128-dimensional expression code, or ``face code'', \textit{i.e.}, the latent that drives the face appearance model in \secref{sec:decoder}. In our system, the body motion model (\secref{sec:body-motion-model}) handles head pose.

The second change concerns the attention pattern. The model in \cite{han2026nodistillation} attends over a sliding causal window frame by frame. Our face motion model runs at \qty{25}{\hertz} (rate of Mimi encoder features) and the surrounding system consumes agent state at \qty{30}{\hertz}. 
This frequency mismatch forces a resampling step, and we choose the block size so that the mapping is integer-aligned: every $5$ generated frames (\qty{25}{\hertz}) correspond to exactly $6$ output frames (\qty{30}{\hertz}). Other block sizes can map to fractional output counts (a block of $4$, for instance, maps to $4.8$ output frames){; our five-frame grouping aligns input and output block boundaries.} Grouping frames this way means output can only be emitted once a group of $5$ is complete. Rather than treat that as a post-hoc buffering step, we fold it into the model and generate all $5$ frames of a group jointly in a single forward pass. The result is block attention: tokens attend bidirectionally \emph{within} a block of $5$ frames and causally \emph{across} blocks.

Block attention adds no input buffering beyond our chosen five-frame interface. A single forward pass produces an entire block, so the generator runs once per $5$ frames rather than once per frame.
 Input-side latency is \qty{240}{\milli\second} at \qty{25}{\hertz}: a block cannot be emitted until the audio for its last frame and the single lookahead frame has arrived. On the quality side, block attention grants extra effective lookahead within the buffered block. Although the model uses a global audio lookahead of only $1$ frame, the bidirectional attention within a block lets earlier frames attend to later frames in the block.

\subsection{Body Motion Model}
\label{sec:body-motion-model}

The goal of the body motion model is twofold: given input audio and user
proxemics signals (the user's position relative to the agent), it should (1) synthesize 3D body motion that is natural and
appropriate (\textit{e.g.,} gesturing during speech), and (2) {locate} and
orient the body in global space relative to the user.

We use a real-time autoregressive generative model based on conditional flow
matching~\cite{flowmatching2023}. At each autoregressive step, the model
generates a short motion chunk $\hat{x}_{t+1,\dots,t+K}$ from recent motion
history and two streaming control signals. Speech conditioning aligns the
timing and intensity of body gestures with the agent's generated audio, while
proxemic conditioning steers the agent toward the user through natural turning
and small-step locomotion. The generated motion is represented with parameters
of the Momentum Human Rig (MHR)~\cite{MHR:2025}, or ``body code'', enabling the model to directly
drive the rendered avatar. We train the model on the AI-agent subset of the
Embody 3D dataset~\cite{mclean2025embody3dlargescalemultimodal}; additional training
and implementation details are provided in
\appref{app:body-motion-model}.
Our goal is to learn the conditional distribution of future motion given the
history and control signals. At inference, we draw a sample by integrating the
learned flow from Gaussian noise:
\begin{equation}
    \begin{aligned}
        \hat{x}_{t+1,\dots,t+K}
        &= f\!\left(\epsilon;\,x_{t-H+1,\dots,t},\,
            z^{a}_{t+1,\dots,t+K},\,c^p_t\right), \\
        \epsilon &\sim \mathcal{N}(0,I).
    \end{aligned}
\end{equation}
where $\epsilon \in \mathbb{R}^{K \times P}$ is sampled Gaussian noise,
$\hat{x}_{t+1,\dots,t+K} \in \mathbb{R}^{K \times P}$ are the sampled motion features ($P$ per frame) over the next $K$ frames, predicted from the past
$H$ observed poses $x_{t-H+1,\dots,t}$,
$z^{a}_{t+1,\dots,t+K}$ are the corresponding Mimi audio latents, and
$c^p_t=[u^r_t;u^h_t]\in\mathbb{R}^{5}$ contains a 2D floor heading and 3D head direction in local frame.

\subsubsection{Architecture}
\label{app:body-motion-model-architecture}

Our backbone is a DiT~\cite{dit2023} that operates on motion features at \qty{30}{fps}. Following the short-horizon autoregressive
formulation of PRIMAL~\cite{primal2025}, each step consumes the five most
recent motion frames and predicts the next $15$ frames, corresponding to a
\qty{500}{\milli\second} motion chunk. The predicted chunk is committed to the output and the last five frames of the chunk subsequently become history for the next step, enabling the generation of
motion sequences of unbounded duration.

Speech and proxemic features are injected into the transformer blocks through
adaptive layer normalization (adaLN)~\cite{perez2018film,dit2023}. Motion
history is passed to the model as tokens (one per frame; \appref{app:body-motion-model-representation}), and concatenated with the noised
tokens of the prediction chunk; this preserves temporal structure and
enables self-attention to establish direct correspondences between each
predicted frame and the recent motion trajectory.

The model is trained with a conditional flow-matching objective that learns a
continuous transport from Gaussian noise to a clean future motion chunk given
the history and control signals. We use a teacher forcing strategy during training,
in which the history window consists of ground-truth motion. At
inference, however, the model must condition on its own earlier predictions.
Although the short prediction horizon keeps each step near its observed context, limiting the error introduced at any
single step, this train-test mismatch can accumulate over a long
autoregressive rollout. We therefore perturb each ground-truth history window
with slight Gaussian noise, exposing the model to
imperfect context.

\subsubsection{Audio Conditioning}
\label{app:body-motion-model-audio}

Speech conditioning encourages the synthesized gestures to follow the rhythm
and semantics of the agent's speech. We encode the waveform with the
Mimi audio codec~\cite{defossez2024moshi},
obtaining features at \qty{12.5}{\hertz}. These features are upsampled to
\qty{30}{fps}, processed by two temporal convolutional blocks, and linearly
projected to $256$-dimensional audio conditioning features. During training, the audio
conditioning input is randomly dropped. At inference time, classifier-free guidance (CFG)~\cite{cfg2022}
combines the conditional and unconditional predictions to strengthen the
relationship between speech and gesture.

Two measures are important for plausible behavior during silence. First, the
captured training audio contains environmental noise and microphone artifacts.
We therefore preprocess all training audio with the Sidon speech-restoration
model~\cite{sidon2026} before extracting Mimi features. Second, an all-zero
CFG condition represents the absence of conditioning, not the semantic state
of an agent that is silently listening. We explicitly distinguish these cases
with a learned $256$-dimensional silence embedding (we explore this further in
\appref{app:body-motion-model-ablations}). Whenever the waveform amplitude
falls below a small threshold, this embedding replaces the audio feature for
that frame. The model can thus learn subdued listening motion without
conflating silence with unconditional generation.

\subsubsection{Proxemics}
\label{app:body-motion-model-proxemics}

\input{figures/proxemics_figure}

A conversational agent should naturally reorient toward the user to make the
interaction more attentive and engaging. The self-supervised targets shown in
\figref{fig:proxemics-conditioning} let us learn this behavior from
single-person motion captures, avoiding the need for dyadic datasets in which
both participants are tracked. See
\appref{app:body-motion-model-representation} for the construction of the
floor-relative reference frame. At inference, the same conditioning channels
accept the live user-relative targets illustrated in
\figref{fig:proxemics-conditioning}. Conditioning on heading and head orientation from a future target frame $\tau = t + 1 + \ell$ (default $\ell = 10$, independent of chunk length $K = 15$) enables the motion prior to
generate the intervening trajectory, encouraging coordinated turns and, when
necessary, small-step locomotion.

The training data predominantly contains gradual turns, so large instantaneous
orientation changes are out of distribution. %
At inference, we clamp requested heading changes to $[-30^\circ,30^\circ]$ around
the agent's current orientation. When the user lies outside this forward cone,
clamping advances the target incrementally, allowing the agent to turn toward the
user over several chunks.

\subsection{Avatar Decoder}
\label{sec:decoder}

Our agents require embodiment for the generated face and body codes, for which we use avatar decoders. We develop person-specific full-body Codec Avatars built on 3D Gaussian Splatting~\cite{kerbl20233d}, which gives us free-viewpoint rendering at interactive rates. 

\subsubsection{Architecture}
\label{sec:decoder:arch}

Similar to~\cite{seamless2025}, we use a deconvolutional network with separate face and body branches that together emit $256$k 3D Gaussian primitives laid out on the body template's UV map. It consumes two driving signals --- a $128$-dimensional expression code, or ``face code'', and the skeleton pose, or ``body code'' --- together with an appearance latent. The body branch encodes the skeleton pose and upsamples it through a convolutional stack, into which the appearance latent is concatenated, to produce a $512\times512$ UV map of per-Gaussian correctives: deltas on position, scale and rotation, together with SH$0$ coefficients. The face branch encodes the face code and decodes it to a $256\times256$ position displacement, which is alpha-blended into the face region of the position map under a soft face mask. Correctives are added to free per-Gaussian base parameters, while opacity is the one parameter with no corrective. The resulting primitive set is transformed to posed space by linear blend skinning and rasterized with Gaussian Splatting.

An avatar decoder driven by pose and expression alone must explain \emph{all} image variation as a function of those inputs. Garment folds and local shading vary between visits to the same pose, so the mapping from pose to appearance is one-to-many. When forced to fit it, the network learns \emph{spurious pose-appearance correlations} --- shading and fold patterns become tied to whatever pose happened to accompany them during capture. At inference this can be visible as appearance that jumps as the body moves.
Following~\cite{steiner2026appearance}, we give the avatar decoder an explicit appearance latent so that this residual variation can be modeled separately from the pose pathway.
During training, a convolutional appearance encoder maps a frame's $1024\times1024$ UV texture to a $16$-channel $32\times32$ spatial latent $z$, which is concatenated into the avatar decoder's feature map at matching $32\times32$ resolution. 
The texture is computed per frame by multi-view consensus projection onto the posed template mesh. We utilize two mechanisms to keep $z$ off the face: the texture is masked by an eroded face mask before encoding, and a loss term penalizes any residual influence of $z$ on the face region. They together confine $z$ to body appearance and leave the face determined by the expression code. 
At inference time, we follow~\cite{Bagautdinov2021driving} and hold $z$ fixed at a single value: we select one capture frame in an open-arm pose whose texture is free of arm–torso occlusion, encode its texture once, and bake the resulting latent into the model as a constant. See \appref{sec:decoder:impl} for implementation details.

\subsubsection{Synthetic Augmentation}
\label{sec:decoder:synth}

A dome capture has a limited time span and cannot cover the full range of facial expressions. A person-specific avatar decoder trained only on dome data reconstructs the capture well, but degrades when driven by out-of-distribution face codes from in-the-wild videos or generative models.

We narrow this gap by augmenting the real multi-view capture with single-view synthetic renders of the same identity performing a much larger corpus of speech and listening.
We use the 2D portrait image generation model paired with the imitator models from~\cite{seamless2025}, conditioned on reference images of the target identity, to render conversational video frames. We use an internal conversational video dataset that contains speech, non-verbal vocalizations, and silent gestures as the expression driving source for the rendered frames. Only the per-frame face code is taken from the driving source; head rotation and translation are instead held constant, taken from the target identity's own conditioning rather than from the driver. Synthetic frames therefore vary \emph{only} in facial expression and do not inject the driver's head motion.

Synthetic frames enter training as a second data source mixed at a \qty{1}{\percent} sampling weight against the real dome capture. The weight is deliberately small: the synthetic renders are single-view, so they carry expression supervision but no multi-view geometric constraint, and over-weighting them degrades geometry. Synthetic frames are paired with a fixed skeleton pose and one virtual face-focused camera, which concentrates their effect on the face branch.

\subsection{Live System}

\begin{figure*}
    \centering
    \input{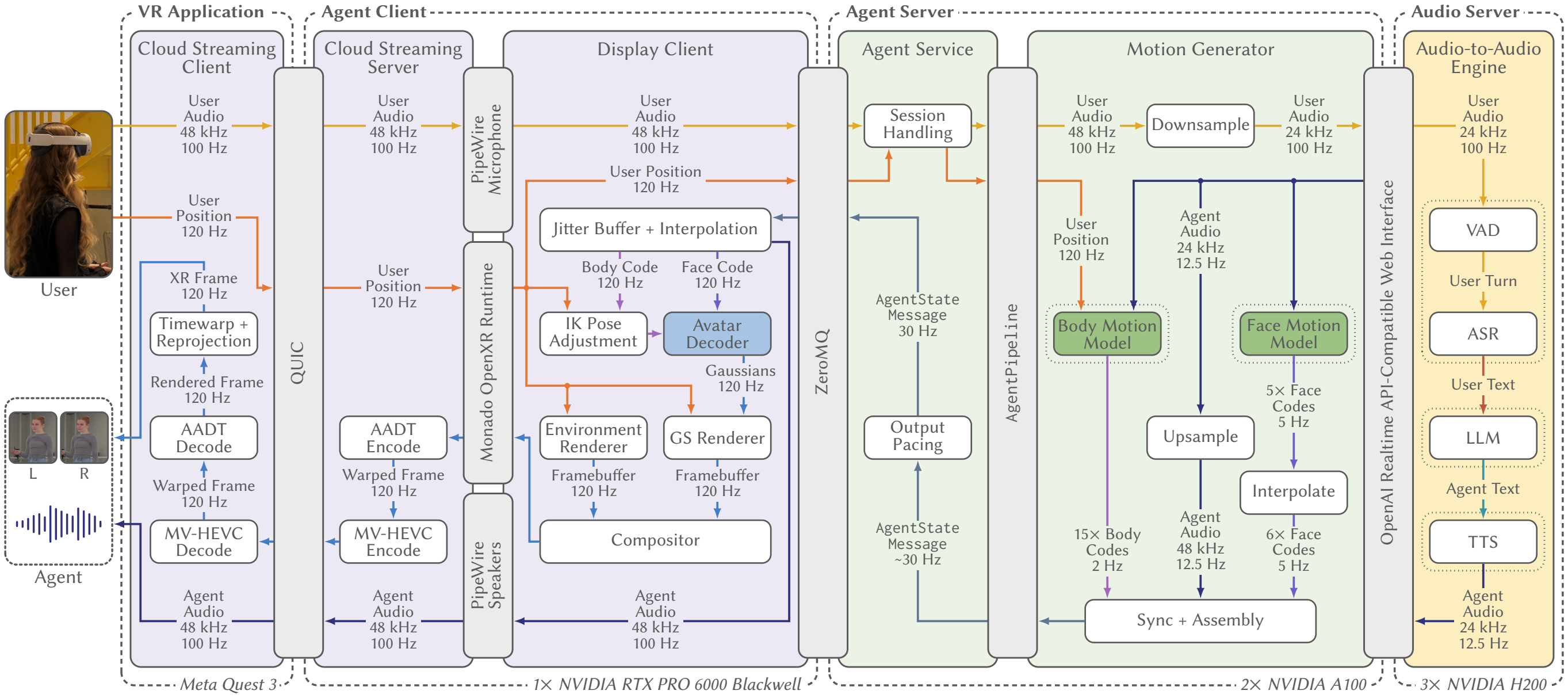}
    \caption{
    Detailed diagram of the end-to-end pipeline. The pipeline is split over multiple compute resources, indicated with dashed lines and labeled with their name (bold, top left) and hardware (italics, bottom right). Compute resources run one or more pipeline stages, drawn as colored boxes. Interfaces between stages are shown in gray. Each stage comprises multiple steps, drawn as small boxes. Steps running on different GPUs are bounded by dotted lines. Where possible, figure colors correspond to those in the high-level diagram in \figref{fig:system-overview}, with warm arrows for user input and cool arrows for agent output.
     }
    \label{fig:codec-agent-server-pipeline}
\end{figure*}

The live system refers to the entire end-to-end pipeline which executes and orchestrates all of the components described above in real-time. This comprises an agent service which abstracts over user connection details, a motion generator which executes motion models on agent audio, an audio-to-audio engine which generates agent audio responses, a display client which executes the avatar decoder and interfaces with the user's VR headset, and a cloud streaming server and client which enable running the display client remotely. %
\figref{fig:codec-agent-server-pipeline} details the end-to-end flow; each stage is described below.

\subsubsection{Agent Service} The Codec Agent interface is straightforward, receiving user input and returning agent codes, both in a streaming fashion. The agent service handles messy real-world details such as user connection over ZeroMQ, session handling, state management, heartbeating, and output pacing, and exposes a clean Python interface, \texttt{AgentPipeline}~(\algref{alg:async-pipeline-interface}). Implementations simply iterate over a user input iterator, containing user audio and position updates, and yield an \texttt{AgentStateMessage} containing synchronized $1/30$\,\unit{\second} chunks of agent audio, face, and body codes. This enables a bring-your-own-pipeline model, letting echo, prototype research, and optimized production pipelines coexist and interchange.

\subsubsection{Motion Generator}

Our specific \texttt{AgentPipeline} implements face and body motion generation by running the two motion models in separate child-processes, each on their own GPU, synchronizing their outputs, and producing batches of inference results. We first pass through input user audio, downsampled to \qty{24}{\kilo\hertz}, to the audio-to-audio engine. User position inputs are cached while we await \qty{80}{\milli\second} agent audio response chunks, with the latest position selected to condition the body motion model. The face motion model is fed the agent audio response directly. In parallel, the agent audio is upsampled to \qty{48}{\kilo\hertz}. The model responses are aligned to the upsampled agent audio, and batches of \texttt{AgentStateMessage}s are then yielded to the agent service. See \algref{alg:pipeline-stream} for details, including barge-in, proxemics state reset, and reconnection.

\paragraph{Face Motion Model}

As mentioned in \secref{sec:facemotion}, the model is set up to run block attention on a block size of 5. In practice this means that the model returns a batch of 5 frames every \qty{200}{\milli\second}, so the first frame of each block waits for 240 ms of audio (5 frames plus 1 lookahead frame) plus the inference time per call. This wait is the same group the 25-to-30 Hz resampling must accumulate anyway (\secref{sec:facemotion}). It also makes it convenient to interpolate each block of 5 expression codes on arrival into 6 samples for the same time window, generating \qty{30}{\hertz} of output from a model that runs at only \qty{25}{\hertz}. This interpolation is done in a manner that is aware of the boundaries, using previously generated values. This upsampling is needed to align with the body motion model and client-side playback, both running at \qty{30}{\hertz}.

\paragraph{Body Motion Model}

The body motion model runs at \qty{2}{\hertz}, generating batched output containing 15 samples per inference, for an effective throughput of \qty{30}{\hertz}. To emit face codes before the first body chunk we populate a static buffer with 12 samples (12 samples at \qty{30}{\hertz} represent \qty{400}{\milli\second}), so that all received face and body codes can be thereafter naively aligned and packaged as a single agent state for animation downstream. We implicitly assume that the face codes are the primary modality aligned with the transmitted audio, while accepting a nominal offset of \qty{400}{\milli\second} between enunciated agent audio and body motion (due to the initial offset buffer){.}

\subsubsection{Audio-to-Audio Engine}

We use the audio-to-audio engine via an OpenAI Realtime API-compatible interface. We asynchronously send user audio in \qty{10}{\milli\second} chunks, and receive agent audio in \qty{80}{\milli\second} chunks, both at \qty{24}{\kilo\hertz}. Similar to the motion generator, each of the models (ASR, LLM, and TTS) runs on a dedicated GPU for performance and timing stability. %
The engine internally handles silence insertion and user barge-in, and thus exposes full-duplex streams. Further details are in \secref{sec:audo-to-audio-implementation} and \appref{app:audio-model}.

\subsubsection{Display Client}
\label{method:display-client}

The display client is the other end of the ZeroMQ interface to the agent server, sending user input microphone and position information, receiving \texttt{AgentStateMessage}s, and decoding and presenting them via the connected display and speakers. The received \texttt{AgentStateMessage}s are buffered and interpolated, allowing smooth motion upsampling to arbitrary rates, and compensation for network jitter. To maximize user flexibility during development, the display client can run on all major desktop platforms (Windows, macOS, and Linux), both headlessly and attached to a display, and can render one (2D) or more (VR) camera views per frame. Evaluations are typically done with the display client running on a Linux server and rendering to an OpenXR device (\figref{fig:codec-agent-server-pipeline}).

\paragraph{Rendering Architecture}

The core rendering architecture follows \cite{agrawal2025gtc}, with multiple Vulkan renderers outputting RGBA framebuffers, and a compositor alpha-blending them together. An environment renderer uses Gaussian Splatting with a custom quadratic kernel function and SH3 coefficients to generate the background, using ${\sim}$4M primitives. %
A separate renderer uses standard Gaussian Splatting for the avatar, with SH0 coefficients per \secref{sec:decoder:arch}, with extra Gaussians to simulate shadows under assumed uniform lighting. The display client synchronizes the compositor output with agent audio and presents both to the system.

\paragraph{IK Pose Adjustment}

For precise control over head pose and lower-latency reaction to user motion, a per-frame IK correction is applied on top of the streamed agent body codes. It adjusts 12 spine, neck, and head DOFs so the head's view direction points at the head of the user. It acts only while the user lies within the agent's frontal 180-degree cone (horizontal angle to the body's facing direction at most 90 degrees) and fades out beyond it. Inside the cone, the regularizer and joint-limit clamps keep the corrected DOFs close to the streamed pose, and all other DOFs keep the streamed motion. This adjustment runs at render time in the display client.

\paragraph{Avatar Decoder}

The primary avatar decoder inference path is via an ONNX graph export, which is then converted into a TensorRT engine for efficient execution on NVIDIA GPUs. For other platforms, especially macOS and integrated GPUs, a separate CPU-based TorchScript inference path also exists. This fallback path is typically paired with smaller avatar decoder models, usually ${\sim}$16k Gaussians instead of ${\sim}$256k, to maintain interactivity on the limited hardware. Each avatar decoder inference is preceded by an FK kernel to convert body codes into the required 3D keypoints. The output Gaussians are then skinned via optimized CUDA or CPU kernels, and then rendered via Gaussian Splatting as described above.

\subsubsection{Cloud Streaming} 
\label{sec:cloud-streaming-method}

Codec Agents exceed the compute budget of current headsets. Rather than scaling them down to run on-device, we decode avatar representations and render stereo views on a server GPU, then stream the result to the Quest~3 as video. The host predicts head pose for a target display time~\cite{lavalle2013prediction}, with frame-release timing controlled separately, while headset-side asynchronous timewarp uses newer tracking to correct residual rotational motion~\cite{antonov2015timewarp}; both compensate for head motion, not delayed animation or speech.

\paragraph{Cloud Streaming Server}
A Linux OpenXR streaming host delivers the frames. An OpenXR API layer supplies the remote viewpoint and captures submitted images, so any compatible OpenXR application can use the same path without adding network code to its renderer. An in-process Monado-derived runtime~\cite{monado} manages the session frame loop and swapchains; its null compositor skips host-side display presentation. The capture layer preserves runtime-owned images before their buffers can be reused and prepares stereo inputs on the GPU. Vulkan--CUDA external-memory interoperation avoids full-frame CPU readback; per-eye copies into NVENC inputs remain on the GPU. We render a wider field of view than the display requires, providing an image margin for reprojection during head motion (\appref{app:streaming-config}). Separately, axis-aligned distortion transmission (AADT)~\cite{aksoy2019link} uses separable nonlinear resampling to allocate more of the encoded sampling budget to the central field of view. We use the native Quest~3 profile, determined by the headset geometry and rendering field of view rather than eye tracking or avatar content. Multiview HEVC (MV-HEVC) encodes the eyes as distinct views with inter-view prediction~\cite{tech2016mvhevc}. Both views form one stereo access unit, transmitted with view metadata over QUIC using Meta's \texttt{mvfst} implementation~\cite{metaMvfst}. A separate audio bridge connects the headset through PipeWire-backed virtual playback and microphone devices, retaining the ordinary Linux audio interface.

\paragraph{Cloud Streaming Client}
Final reprojection and presentation remain on the headset. The Quest~3 decodes both views into GPU surfaces for its Vulkan rendering pipeline and applies the corresponding AADT rectification map, while streaming head pose and microphone audio back to the host.
\section{Results}

We first evaluate  our end-to-end system qualitatively with a user study focused on the complete experience. Then, we present additional quantitative evaluations for the constituent system parts.

\subsection{End-to-End User Study}

\begin{figure*}[t]
    \centering
    \newlength{\panelwidth}
    \setlength{\panelwidth}{\dimexpr\linewidth/6\relax}

    \begin{subfigure}[t]{\panelwidth}
        \centering
        \includegraphics[width=\linewidth]{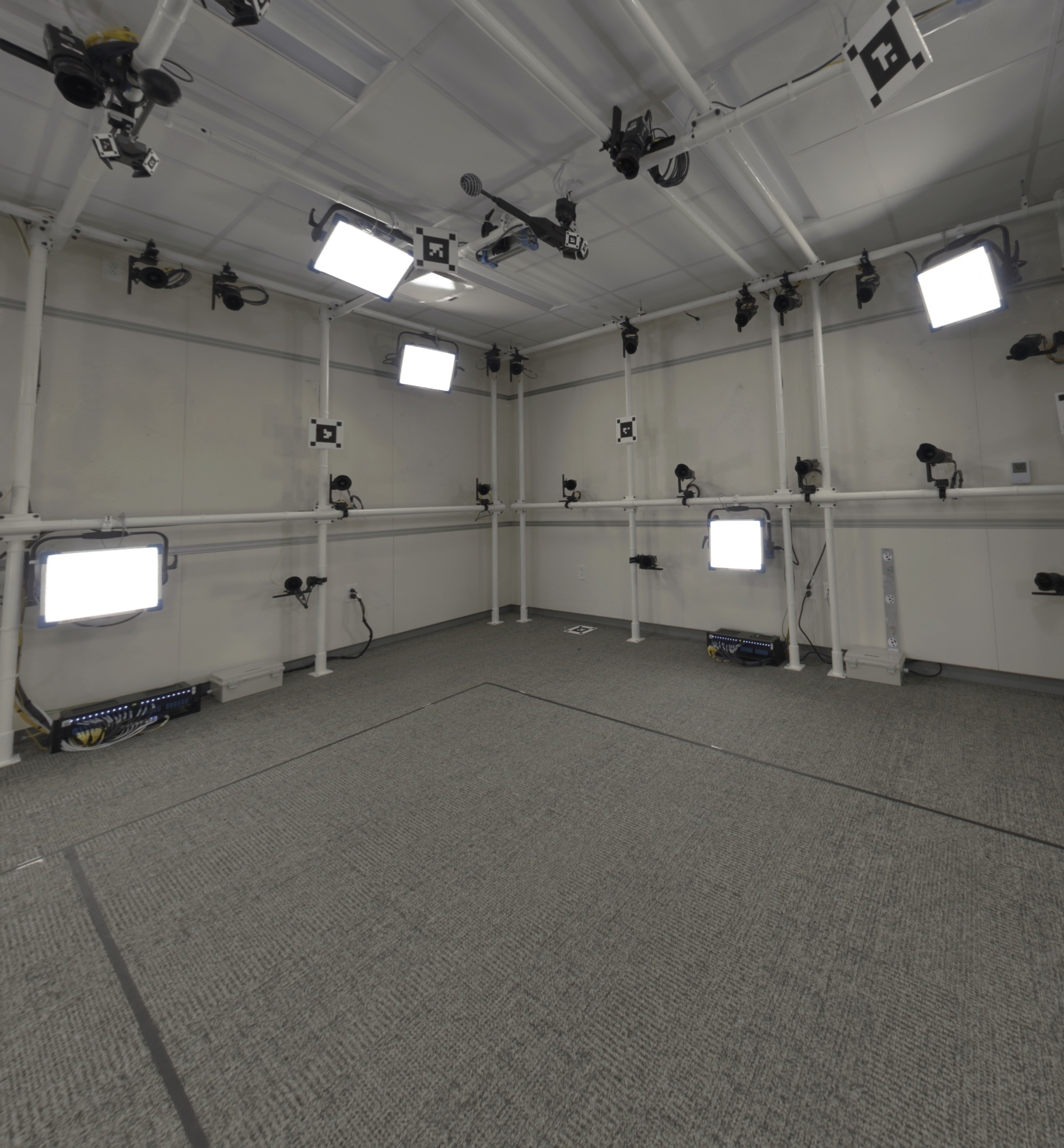}
        \caption{Audio-only}
        \label{fig:audio}
    \end{subfigure}%
    \begin{subfigure}[t]{\panelwidth}
        \centering
        \includegraphics[width=\linewidth]{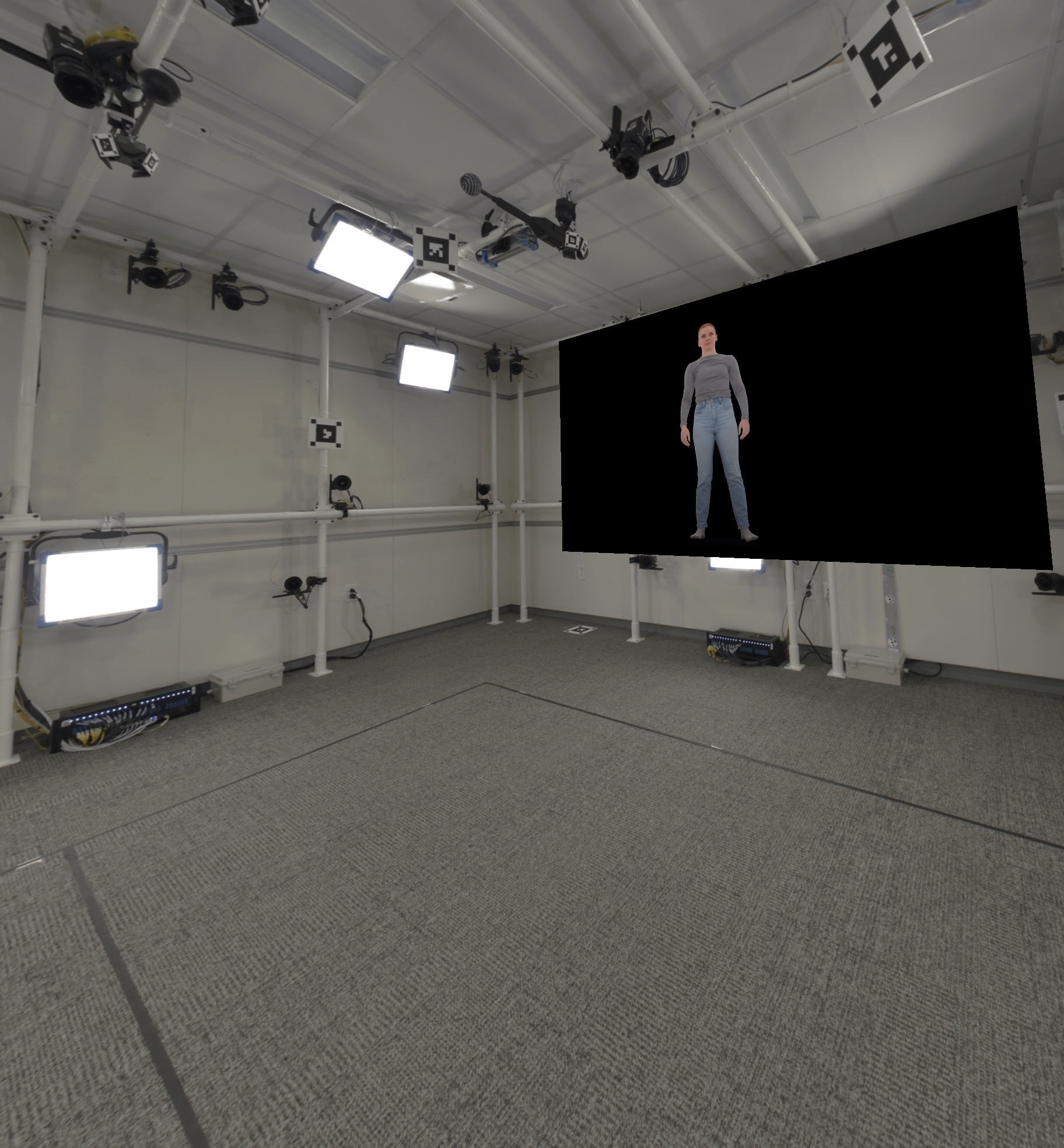}
        \caption{2D}
        \label{fig:2d}
    \end{subfigure}%
    \begin{subfigure}[t]{\panelwidth}
        \centering
        \includegraphics[width=\linewidth]{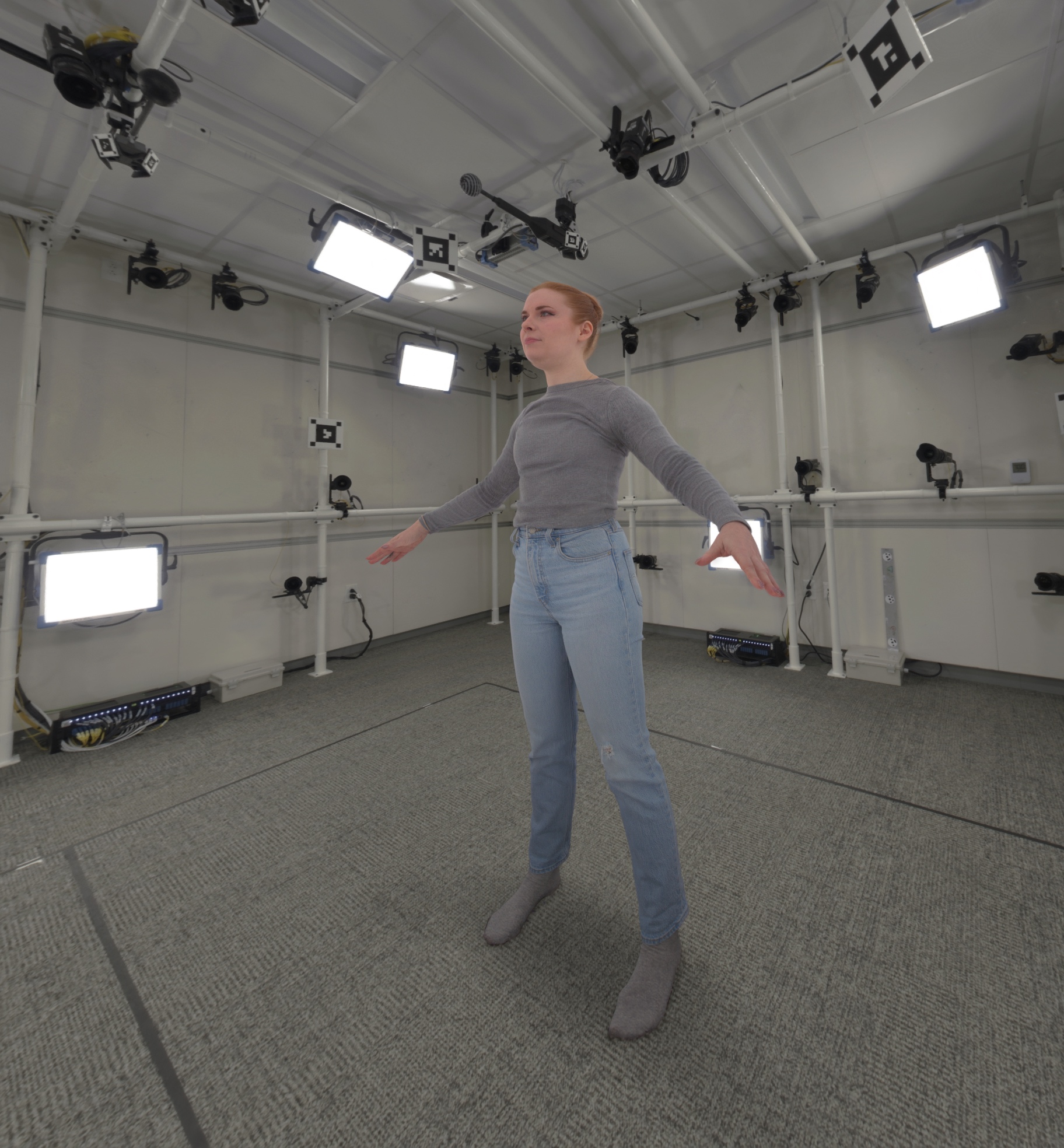}
        \caption{Head}
        \label{fig:head}
    \end{subfigure}%
    \begin{subfigure}[t]{\panelwidth}
        \centering
        \includegraphics[width=\linewidth]{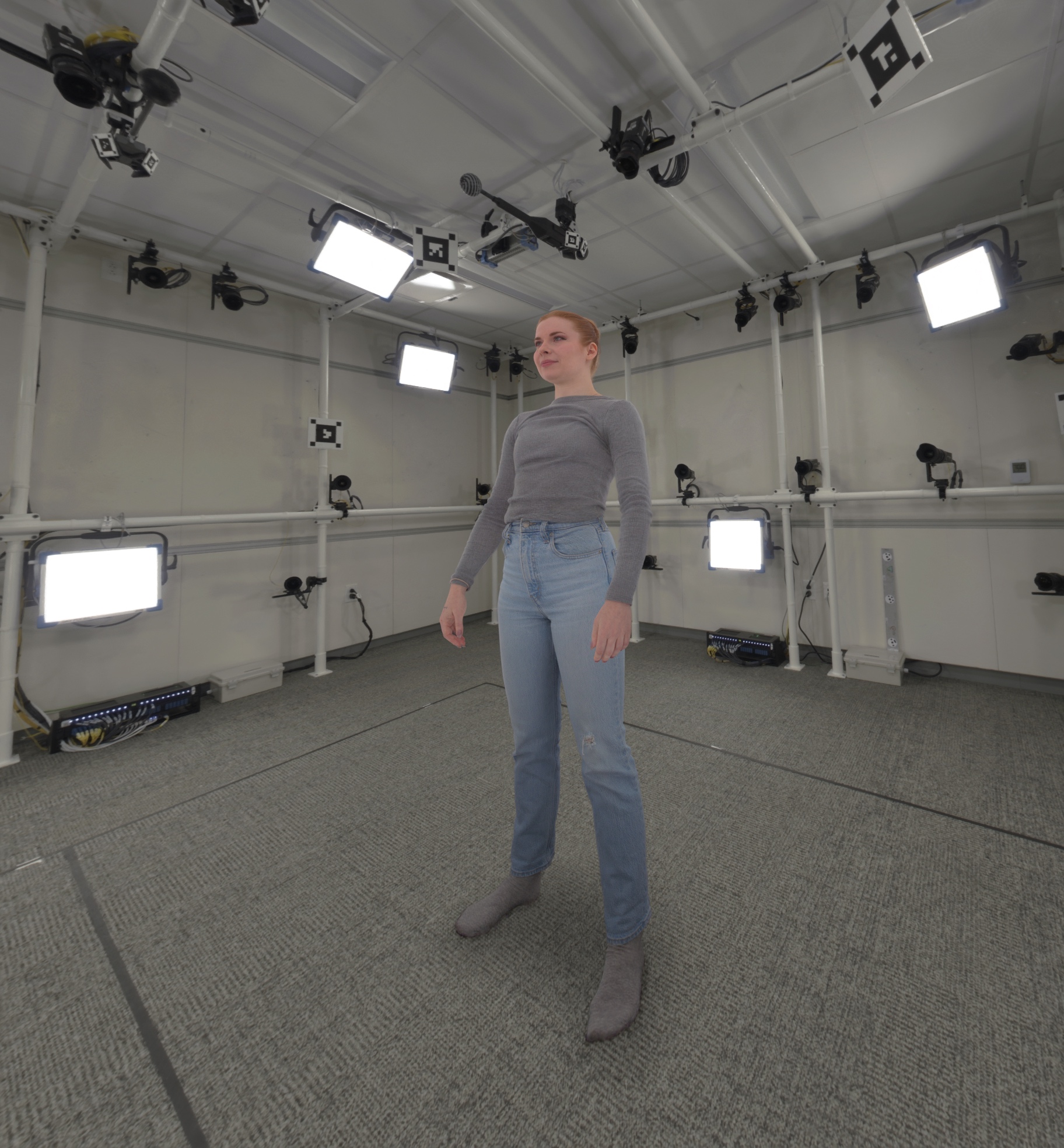}
        \caption{Head+Body}
        \label{fig:head-body}
    \end{subfigure}%
    \begin{subfigure}[t]{\panelwidth}
        \centering
        \includegraphics[width=\linewidth]{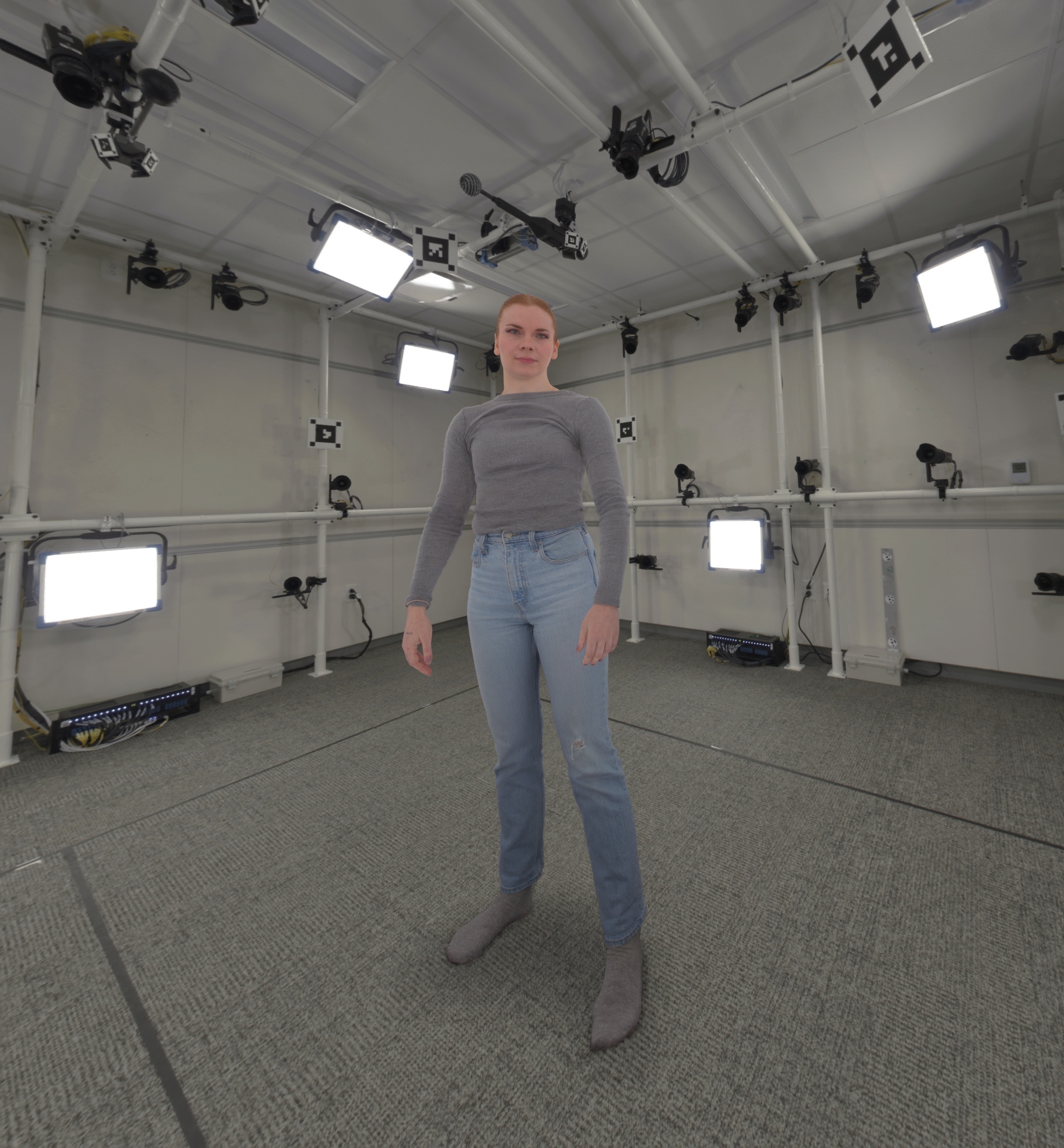}
        \caption{H+B+P}
        \label{fig:head-body-prox}
    \end{subfigure}%
    \begin{subfigure}[t]{\panelwidth}
        \centering
        \includegraphics[width=\linewidth]{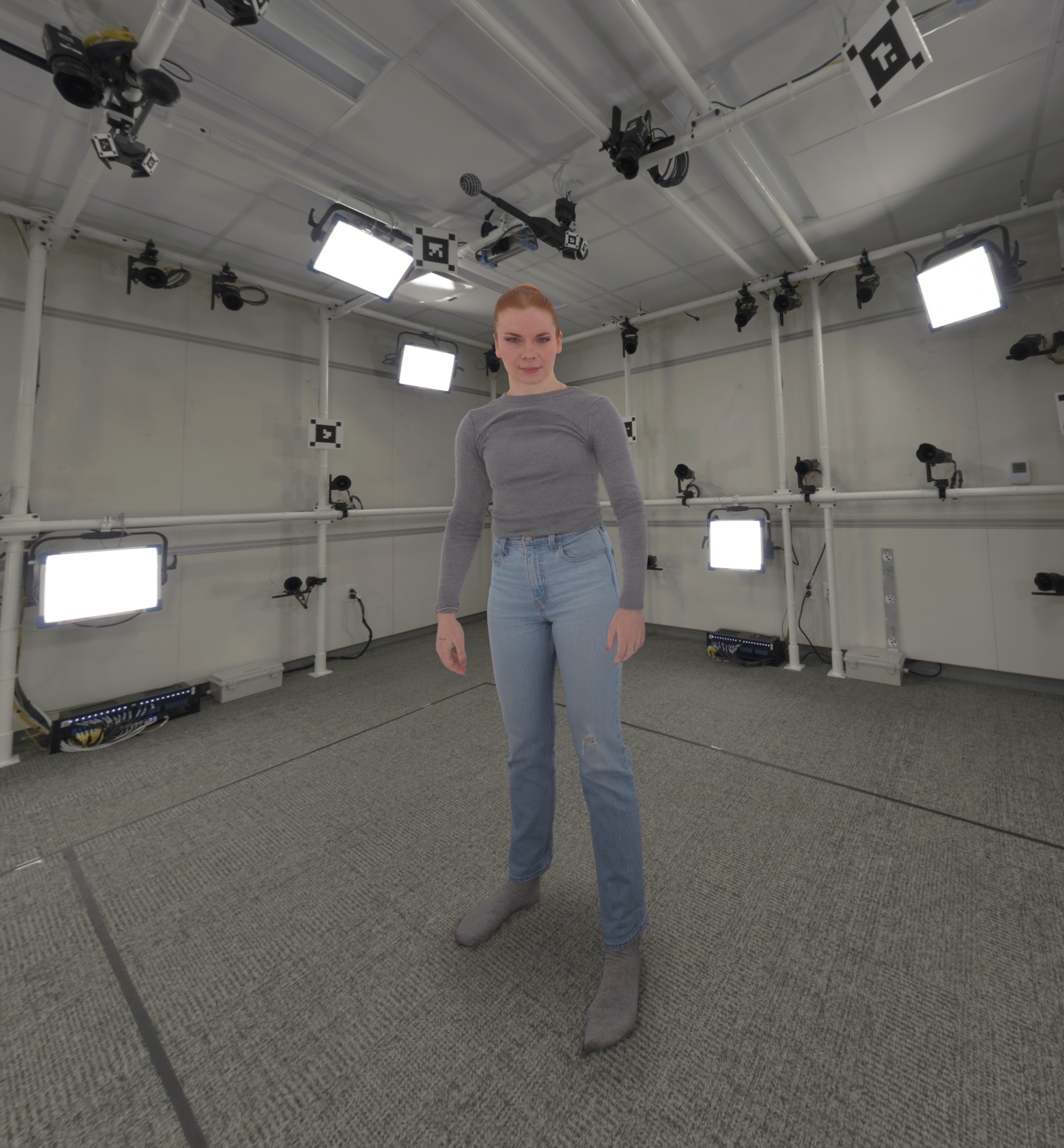}
        \caption{H+B+P+IK}
        \label{fig:head-body-prox-ik}
    \end{subfigure}

    \caption{The six versions shown in our user study, pictured with the user and camera to the side of the agent to indicate user-position-awareness (proxemics and IK). Participants were encouraged to walk around freely. The \textit{Audio-only} baseline in \figref{fig:audio} simulates a phone call or audio-only agent interaction, as in \cite{sesame2025app}. The \textit{2D} baseline in \figref{fig:2d} uses a panel presentation like \cite{mughal2026miburi}, with our models, where a 3D representation of an agent is drawn on a 2D panel. The \textit{Head} version in \figref{fig:head} has the agent's body locked in an A-pose facing forward, with only facial motion from the face motion model (\secref{sec:facemotion}) enabled. The \textit{Head+Body} version in \figref{fig:head-body} adds body motion (\secref{sec:body-motion-model}), supplying a fixed user position to the body motion model. The \textit{H+B+P} version in \figref{fig:head-body-prox} supplies the real user position to the proxemics conditioning (\secref{app:body-motion-model-proxemics}), enabling the agent to respond to the user's position and look in their general direction, subject to client-server network and body motion model latency. The full version of our system, \textit{H+B+P+IK}, in \figref{fig:head-body-prox-ik}, adds an inverse-kinematics solver to the display client (\secref{method:display-client}) to direct the agent's head view direction at the user at render time.}
    \label{fig:study-images}
\end{figure*}

\begin{table*}[htbp]
  \centering
  \begin{tabular}{lcccccc}
    \toprule
     & Co-Presence $\uparrow$ & Face-to-Face Similarity $\uparrow$ & Naturalness $\uparrow$ & Comfort $\uparrow$ & Excitement $\uparrow$ & Delight $\uparrow$ \\
    \midrule
    Audio-only & 3.05 $\pm$ 1.36 & 1.85 $\pm$ 1.09 & 1.95 $\pm$ 0.83 & 2.85 $\pm$ 1.23 & 2.45 $\pm$ 0.89 & 1.90 $\pm$ 0.79 \\
    2D & 2.40 $\pm$ 1.54 & 1.80 $\pm$ 0.95 & 2.15 $\pm$ 0.93 & 2.85 $\pm$ 1.18 & 2.65 $\pm$ 1.04 & 1.90 $\pm$ 0.85 \\
    Head & 3.55 $\pm$ 1.39 & 2.05 $\pm$ 1.05 & 1.85 $\pm$ 0.81 & 2.35 $\pm$ 1.39 & 2.25 $\pm$ 1.07 & 1.85 $\pm$ 0.75 \\
    Head+Body & 4.10 $\pm$ 1.07 & 2.90 $\pm$ 1.25 & 2.40 $\pm$ 1.31 & \underline{3.00 $\pm$ 1.21} & 2.90 $\pm$ 1.07 & \underline{2.50 $\pm$ 1.15} \\
    H+B+P & \underline{4.25 $\pm$ 0.72} & \underline{3.20 $\pm$ 1.20} & \underline{2.75 $\pm$ 1.02} & \textbf{3.10 $\pm$ 1.07} & \underline{2.95 $\pm$ 1.05} & 2.35 $\pm$ 0.93 \\
    H+B+P+IK & \textbf{4.30 $\pm$ 0.73} & \textbf{3.45 $\pm$ 1.10} & \textbf{2.90 $\pm$ 1.33} & 2.90 $\pm$ 1.21 & \textbf{3.20 $\pm$ 1.15} & \textbf{2.65 $\pm$ 1.09} \\
    \bottomrule
  \end{tabular}
    \caption{Mean $\pm$ standard deviation for the per-axis ratings provided by each of the 20 user study participants for each demo, with \textbf{highest} and \underline{second-highest} means emphasized per axis. Each participant rated each of the six ablated versions of the system immediately after experiencing it, and was able to adjust their ratings at the end if they wished. The metrics above capture the participants' final ratings. Detailed distributions and exact survey questions are provided in \figref{fig:study-results}. Our full method, \textit{H+B+P+IK}, achieves the highest mean in each axis, except Comfort, where it scores third. Our full method without inverse-kinematics adjustments, \textit{H+B+P}, scores highest in Comfort. Participant feedback indicates that this may be due to the agent's head orientation feeling more ``intentional'' in \textit{H+B+P} than in \textit{H+B+P+IK}, where the IK directs the agent's head toward the participant's head position, and can feel ``a bit too much.''}
\label{tab:results:intro:mean}
\end{table*}

We evaluate our method end-to-end with an exploratory user study of 20 participants. Each participant completed an initial questionnaire, describing their familiarity level and expertise with XR technology, virtual avatars, and agents. See \figref{fig:participant-background} for demographics results. They each then saw a set of six different ablated versions of the system in VR, as shown in \figref{fig:study-images}, for up to \qty{2}{\minute} per version or until they had made a rating decision, whichever came sooner. All versions, including baselines, were presented uniformly: in VR and with our live system. This was done to prevent system-level differences such as avatar appearance and VR comfort from skewing the results. Participants were free to walk around as they wished.

Each study began with an audio-only baseline (\textit{Audio-only}, \figref{fig:audio}) similar to a phone call or \cite{sesame2025app}, followed by a randomized order of a 2D baseline (\textit{2D}, \figref{fig:2d}) {using a panel presentation as in \cite{mughal2026miburi}}, face motion (\textit{Head}, \figref{fig:head}), face and body motion (\textit{Head+Body}, \figref{fig:head-body}), face and body motion with proxemics conditioning (\textit{H+B+P}, \figref{fig:head-body-prox}), and face and body motion with proxemics conditioning and inverse kinematics adjustments (\textit{H+B+P+IK}, \figref{fig:head-body-prox-ik}), i.e. the full system. Participants were asked to rate their experience with each on multiple axes after seeing each version, and then were allowed to adjust their per-experience ratings at the end of the study. \tableref{tab:results:intro:mean} shows the aggregated per-axis results. Our method has the highest mean in all measured axes except comfort, where it ranks 3rd. %

Participants additionally provided a stack-ranking of all six versions. We treated these rankings as ballots and ran instant-runoff voting to summarize preferences, shown in \tableref{tab:results:intro:irv}. The final ordering shows that our complete system (\textit{H+B+P+IK}) is preferred by the majority over all ablated versions and baselines.

We analyzed participants' rankings of the six conditions with a Friedman test, which revealed a significant effect of condition, $\chi^2(5, N = 20) = 25.77$, $p < .001$, Kendall's $W = .26$, indicating modest agreement among participants. Post-hoc Nemenyi tests (CD = 1.69) showed that both proxemics conditions (mean ranks: \textit{H+B+P} = 2.70; \textit{H+B+P+IK} = 2.15) were ranked significantly more favorably than the audio-only and face motion conditions (all $p < .05$; \tableref{tab:nemenyi}). Participants preferred the \textit{H+B+P+IK} condition over \textit{2D} (mean rank 2.15 vs. 3.45), but this difference was not significant (mean-rank difference: 1.30). Rank differences among animated 3D conditions were also not significant. 
\begin{table}[tbp]
  \centering
  \begin{tabular}{lcccccc}
    \toprule
     & \multicolumn{6}{c}{Votes per IRV round} \\
    \cmidrule(lr){2-7}
    Version & 1 & 2 & 3 & 4 & 5 & 6 \\
    \midrule
    \textbf{H+B+P+IK} & \textbf{11} & \textbf{11} & \textbf{11} & \textbf{11} & \textbf{13} & \textbf{20} \\
    \underline{H+B+P} & \underline{4} & \underline{4} & \underline{4} & \underline{5} & \underline{7} & --- \\
    2D & 2 & 2 & 3 & 4 & --- & --- \\
    Head+Body & 2 & 2 & 2 & --- & --- & --- \\
    Audio-only & 1 & 1 & --- & --- & --- & --- \\
    Head & 0 & --- & --- & --- & --- & --- \\
    \bottomrule
  \end{tabular}
\caption{Instant-runoff voting (IRV) results from the stack-ranking provided by participants at the end of the study. Generating the stack-ranking requires participants to consider each experience holistically, rather than on the explicitly surveyed axes (see \figref{fig:study-results}). This enables running IRV to completion, creating a total ordering of the six conditions. The full system, \textit{H+B+P+IK}, was preferred by the majority, with both proxemics-aware versions, full and \textit{H+B+P}, taking \textbf{first} and \underline{second} places respectively.}
  \label{tab:results:intro:irv}
\end{table}

\subsection{Audio-to-Audio Engine}
\subsubsection{Datasets} We synthesize around 100k hours of audio from Llama-generated text, Project Gutenberg~\cite{project_gutenberg_2026} text, and Fisher~\cite{cieri2004fisher} transcripts. For self-training, we use the same text and generate audio with our base model and discard low quality audio. 

\begin{table*}[!ht]
    \centering
    \newcommand{\hd}[1]{{\normalfont #1}}
    \resizebox{\textwidth}{!}{%
    \begin{tabular}{l ccc ccc ccc ccc}
    \toprule
     & \multicolumn{3}{c}{\hd{Short ($\sim$5 words)}} & \multicolumn{3}{c}{\hd{Medium ($\sim$30 words)}} & \multicolumn{3}{c}{\hd{Long ($\sim$100 words)}} & \multicolumn{3}{c}{\hd{All}} \\
    \cmidrule(lr){2-4} \cmidrule(lr){5-7} \cmidrule(lr){8-10} \cmidrule(lr){11-13}
    \hd{Model} & \hd{WER} & \hd{UTMOS} & \hd{SpSim} & \hd{WER} & \hd{UTMOS} & \hd{SpSim} & \hd{WER} & \hd{UTMOS} & \hd{SpSim} & \hd{WER} & \hd{UTMOS} & \hd{SpSim} \\
    \midrule
    \hd{CSM}~\cite{sesame2025csm} & 2.99 & 3.62 & 0.896 & 0.98 & 3.89 & 0.970 & 2.33 & 3.64 & 0.969 & 2.10 & 3.72 & 0.945 \\
    \hd{Kyutai}~\cite{zeghidour2025streaming}  & \textbf{1.56} & 3.83 & 0.917 & 0.50 & 3.55 & 0.969 & 1.16 & 2.39 & 0.965 & \textbf{1.07} & 3.26 & 0.950 \\
    \hd{Voxtral TTS}~\cite{liu2026voxtral} & 2.36 & 4.18 & -- & \textbf{0.40} & 4.34 & -- & \textbf{0.46} & \textbf{4.28} & -- & \textbf{1.07} & 4.27 & -- \\
    \midrule
    \hd{Ours} & 6.97 & 3.92 & 0.910 & 2.84 & 4.17 & 0.969 & 3.77 & 4.02 & \textbf{0.972} & 4.53 & 4.04 & 0.951 \\
    \hd{Ours}$^\dagger$  & 2.04 & 4.09 & 0.920 & 0.50 & 4.19 & 0.969 & 0.88 & 3.99 & 0.971 & 1.14 & 4.09 & \textbf{0.954} \\
    \hd{Ours}$^\ddagger$ & 2.27 & \textbf{4.26} & \textbf{0.922} & 0.47 & \textbf{4.40} & \textbf{0.973} & 0.52 & 4.24 & 0.965 & 1.09 & \textbf{4.30} & 0.953 \\
    \bottomrule
    \end{tabular}
    }
    \caption{Quantitative results on transcripts of different lengths. Each category has 2000 transcripts randomly generated by an LLM. WER in \% (lower is better); UTMOS and SpSim, higher is better. Fine-tuned only on synthetic data from Kyutai, our TTS model (Ours) already exceeds CSM and Kyutai in UTMOS, though not in WER. Self-training (Ours$^\dagger$) further improves performance, especially WER. With reference audio mining (Ours$^\ddagger$), selected voices achieve comparable automatic results to the strongest baseline (Voxtral) which to the best of our knowledge is trained with a large amount of real and synthetic data.}
    \label{tab:tts_quantitative_comparison}
\end{table*}

\subsubsection{Metrics} We report Word Error Rate (WER), UTMOS~\cite{saeki2022utmos} and speaker similarity (SpSim) between the generated and original target speech. For WER, we employ Whisper-large-v3~\cite{radford2023robust} to transcribe the generated audio. For speaker similarity, we use WavLM-large~\cite{chen2022wavlm}.

\subsubsection{Training and Inference Details} We train using AdamW optimizer with batch size of 16 and bfloat16 automatic mixed precision for a total of 1M iterations. Rejection Sampling and self-training are then applied to train the model for another 250k iterations wherein we select the top candidates out of 10 candidate generations per text input using UTMOS, WER, and speaker similarity as the quality metrics. Our model generates one Mimi frame at a time using 50 DDPM steps, noise standard deviation $0.7$, classifier-free-guidance scale $1.5$, semantic temperature $1.0$, top-k$=50$, and EOS threshold $0.5$. The Mimi decoder begins streaming waveform windows after approximately six latent frames. We use CUDA-graph denoising and a compiled backbone with a pre-allocated KV cache.

\subsubsection{Results} In \tableref{tab:tts_quantitative_comparison}, we compare the quantitative results of our speech generation against the CSM~\cite{sesame2025csm}, Kyutai TTS~\cite{zeghidour2025streaming}, which generates our training data, and Voxtral TTS~\cite{liu2026voxtral} on LLM generated text of different length. Our base model (Ours) is trained with the data generated by Kyutai. We then fine-tune the model with self-training (Ours$^\dagger$). Furthermore, among all voices we also report the voices that our model performs the best which we call reference audio mining (Ours$^\ddagger$). Self-training improves on CSM's automatic metrics; mined-reference results describe selected voices.

\begin{table}[t]
\centering
\begin{tabular}{cccc ccc}
\toprule
CFG & Std & Steps & Chunking & WER & UTMOS & SpSim \\
\midrule
1.5\rlap{$^*$} & 0.7\rlap{$^*$} & 50\rlap{$^*$} & \checkmark\rlap{$^*$} & 1.14 & 4.09 & \textbf{0.954} \\
\midrule
1.0 & 0.7  & 50  & \checkmark & 1.44 & 4.07 & 0.950 \\
1.2 & 0.7  & 50  & \checkmark & 1.12 & \textbf{4.16} & 0.953 \\
2.0 & 0.7  & 50  & \checkmark & 1.42 & 3.85 & 0.951 \\
\midrule
1.5 & 0.25 & 50  & \checkmark & 1.12 & 4.13 & 0.953 \\
1.5 & 1.0  & 50  & \checkmark & 1.24 & 4.05 & 0.953 \\
\midrule
1.5 & 0.7  & 20  & \checkmark & \textbf{1.05} & 4.11 & 0.953 \\
1.5 & 0.7  & 100 & \checkmark & 1.20 & 4.04 & 0.953 \\
\midrule
1.5 & 0.7  & 50  & $\times$   & 4.85 & 4.03 & 0.952 \\
\bottomrule
\end{tabular}
\caption{Ablation of our audio model (self-training). The first row is the default setting ($^*$), chosen to match our base model before self-training. The deployed demo voice uses a CFG scale of 1.8 (\appref{app:audio-model}).}
\label{tab:tts_ablation}
\end{table}
 
In \tableref{tab:tts_ablation}, we compare our trained model under different settings: CFG scale, standard deviation of the diffusion head's initial noise, diffusion steps, and no chunking during inference.

\subsection{Face Motion Model}

\subsubsection{Datasets}
The model's expression codes are defined by the avatar decoder it was trained against. For this reason in this work we use two corpora: one for training the model employed in the system, and one for comparisons with the baselines. The first is an internal synthetic corpus of \num{2.17}M text-to-speech sentences rendered as an avatar by a video diffusion model (\num{9452} hours, \num{160} voices), from which expression codes are extracted in the space of the 3D agent the system drives. The second, curated in~\cite{chu2026fallingwater} and used in~\cite{han2026nodistillation}, comprises \num{34906} clips from \num{832} identities. It is the corpus the baselines are defined on. Both trained models are otherwise identical in architecture and training recipe.

\subsubsection{Metrics}
As quantitative metrics we use the lip-sync error confidence and distance (LSE-C and LSE-D)~\cite{chung2016syncnet,prajwal2020wav2lip}, the Sync Score from~\cite{chu2026fallingwater}, and the within-clip Expression Variance ratio of the generated motion relative to the ground truth~\cite{han2026nodistillation}. All results are reported on a fixed set of 64 held-out clips from the dataset in~\cite{chu2026fallingwater}, and, since all methods are stochastic, we draw 64 samples per clip and average each metric over the draws. 
The Sync Score and Expression Variance are computed directly on expression codes, so they are only defined for models that share the code space of the ground truth; for the model trained on the synthetic corpus, whose codes belong to a different avatar decoder, we report only the video-based LSE metrics. 

LSE-C and LSE-D are computed on videos rendered from the expression codes with the 2D portrait model of~\cite{seamless2025} (also used for synthetic augmentation in \secref{sec:decoder:synth}), rather than the avatar decoder of \secref{sec:decoder}; the ground-truth row renders the ground-truth codes the same way. Since the training and evaluation data, the renderer, and the baselines all differ from the avatar decoder experiments (\secref{sec:eval:decoder}), LSE values are comparable within each table but not across them.

\subsubsection{Training and Inference Details}

The generator uses $d=512$, 8 heads, and two acausal plus six causal layers over a 64-frame receptive field, with block-causal attention (block $5$, \qty{200}{\milli\second}) and one frame of audio lookahead. Both discriminators are multi-scale, with temporal scales $[1,2,4,8]$ and 32 channels. %
We train \num{200000} steps at batch size 16 on 128-frame crops (25 blocks plus 3 frames) across 8 H200 GPUs. The first \num{5000} steps use only an $L_1$ loss; then generator and discriminator alternate under a hinge objective with feature matching and a mode-seeking diversity term (weights 2.0 and 1.0), using AdamW ($\beta=(0.5,0.9)$) at $1{\times}10^{-4}$ and $2{\times}10^{-4}$ respectively.

\subsubsection{Results} We compare against four state-of-the-art baselines:  ARTalk~\cite{chu2025artalk}, DiffPoseTalk~\cite{sun2024diffposetalk}, Fallingwater~\cite{chu2026fallingwater}, and the original GAN of~\cite{han2026nodistillation}~(\tableref{tab:face-motion:baselines}). Our same-corpus model has the highest Sync Score; video-based comparisons differ in training data and head pose.

\begin{table}[t]
  \centering
  \small
  \setlength{\tabcolsep}{4pt}
  \begin{tabular}{lccllll}
    \toprule
    Method & Data & Pose & LSE-C $\uparrow$ & LSE-D $\downarrow$ & Sync $\uparrow$ & Expr.\ Var \\
    \midrule
    Ground truth & -- & -- & 4.680 & 7.061 & 0.923 & 1.000 \\
    \midrule
    ARTalk & R & \checkmark & 3.808 & 9.370 & 0.234 & 1.400 \\
    DiffPoseTalk & R & \checkmark & 3.849 & 7.795 & 0.577 & 0.759 \\
    Fallingwater & R & \checkmark & \secondbest{4.604} & \thirdbest{7.702} & \thirdbest{0.696} & \firstbest{0.980} \\
    FaceGAN & R & \checkmark & 3.844 & 7.927 & \secondbest{0.877} & \secondbest{0.965} \\
    \midrule
    Ours & R & $\times$ & \thirdbest{4.297} & \secondbest{7.642} & \firstbest{0.906} & \thirdbest{1.084} \\
    Ours & S & $\times$ & \firstbest{4.752} & \firstbest{6.880} & -- & -- \\
    \bottomrule
  \end{tabular}
\caption{Comparison with baselines. Data indicates the training data: R = dataset curated in~\cite{chu2026fallingwater}, S = our synthetic corpus. All methods are evaluated on 64 held-out test clips from R. Pose indicates whether a model also predicts head pose ($\checkmark$) or only expressions ($\times$); models that predict head pose are evaluated with their own predicted pose, expression-only models with ground-truth pose. \firstbest{First-best}, \secondbest{second-best}, \thirdbest{third-best}. Ranking direction per arrow. Expr.\ Var is the within-clip expression variance ratio to ground truth (best: $1.0$; baseline Sync/Expr.\ Var:~\cite{han2026nodistillation}).}
\label{tab:face-motion:baselines}
\end{table}

\begin{table}[!tb]
\centering\small
\setlength{\tabcolsep}{3.5pt}
\caption{\textbf{Proxemic lookahead.} Reducing lookahead to zero produces jerkier motions; in live demos, excessive lookahead over-smooths motion.}
\label{tab:body-motion-model-abl-lookahead}
\begin{tabular}{@{}lrrrrr@{}}
\toprule
 & & \textbf{Gesturing} & \textbf{Foot} & \multicolumn{2}{c}{\textbf{Jerk} ($\times$GT, $\to$1.00)} \\
\cmidrule(l){5-6}
\textbf{Lookahead frames} & \textbf{FID}\,$\downarrow$ & \textbf{in silence} & \textbf{skating} & \textbf{wrist} & \textbf{root} \\
 & & $\to$GT & $\to$GT & \emph{abs.} & \emph{abs.} \\
\midrule
\emph{Ground truth} & -- & 0.721 & 0.0559 & 1.00 & 1.00 \\
\midrule
0 & 1.077 & 0.612 & 0.0557 & 2.47 & 3.79 \\
10 \emph{(base)} & 0.975 & 0.698 & 0.0495 & 2.05 & 3.00 \\
20 & 0.931 & 0.778 & 0.0254 & 2.39 & 2.93 \\
\bottomrule
\end{tabular}
\end{table}

\subsection{Body Motion Model}
On an A100, optimized inference takes \qty{71}{\milli\second} per 15-frame (\qty{500}{\milli\second}) chunk versus \qty{551}{\milli\second} in eager mode. The proxemic-lookahead ablation (\tableref{tab:body-motion-model-abl-lookahead}) compares generated and captured motion; FID uses features from a motion autoencoder. The default ten-frame lookahead lowers FID and wrist/root jerk relative to zero lookahead. Twenty frames further lower FID but increase wrist jerk. All generated variants have higher jerk than captured motion. Metric definitions and other ablations are in \appref{app:body-motion-model-ablations}.

\subsection{Avatar Decoder}
\label{sec:eval:decoder}

\begin{table}[!t]\centering\small
\begin{tabular}{lcccc}
\toprule
Variant & LSE-C $\uparrow$ & LSE-D $\downarrow$ & corr $\uparrow$ & Closure F1 $\uparrow$ \\
\midrule
Ground truth & $7.03$ & $7.45$ & --- & --- \\
\midrule
nRFGCA    & $5.76$ & $8.58$ & $0.941$ & $0.697$ \\
Ours       & $\textbf{6.15}$ & $\textbf{8.15}$ & $\textbf{0.955}$ & $\textbf{0.771}$ \\
\midrule
Ours w/o synth  & $5.73$ & $8.59$ & $0.941$ & $0.701$ \\
Ours w/o latent & $6.11$ & $8.26$ & $\textbf{0.955}$ & $0.766$ \\
\bottomrule
\end{tabular}
\caption{Lip sync evaluation of the avatar decoder on held-out conversational sequences. \textbf{Bold} = best, excluding the ground truth row, whose corr and Closure F1 are undefined (---), since these metrics use it as reference.}
\label{tab:decoder:lipsync}
\end{table}

\begin{figure}[!t]
  \centering
  \makebox[0.2\linewidth]{Source}%
  \makebox[0.2\linewidth]{nRFGCA}%
  \makebox[0.2\linewidth]{Ours}%
  \makebox[0.2\linewidth]{w/o latent}%
  \makebox[0.2\linewidth]{w/o synth}\\[1pt]
  \includegraphics[width=\linewidth]{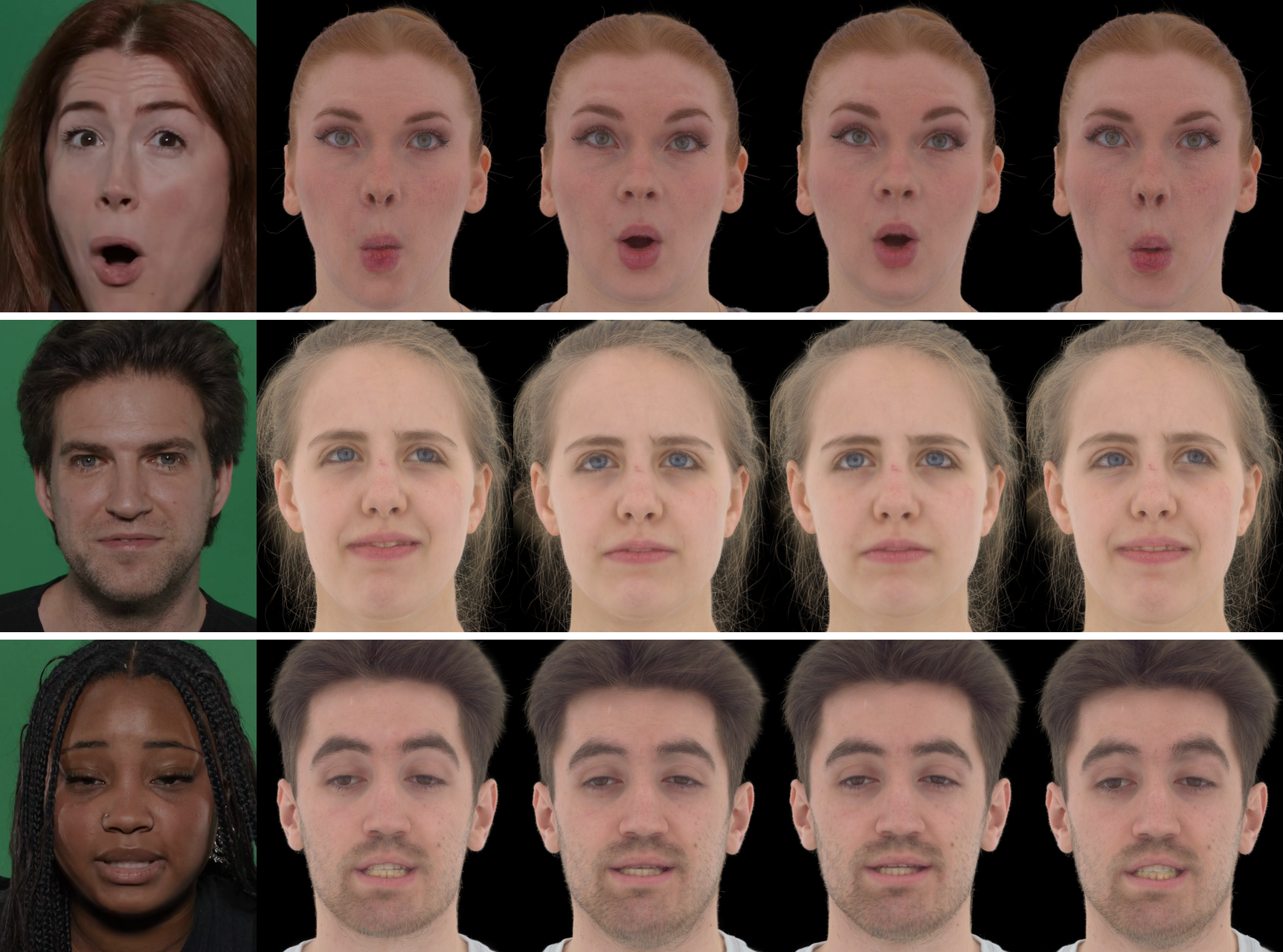}
  \caption{Lip sync under held-out conversational driving. The leftmost column is the driving actor; the rest are driven by its expression code.}
  \label{fig:decoder:qual}
\end{figure}

We compare the lip sync with a convolutional decoder baseline that is close to a non-relightable version of the RFGCA model~\cite{wang2025relightable}, which we denote \emph{nRFGCA}. We additionally ablate the design choices of our model: augmentation with synthetic training data, and the appearance latent. The baselines use the same $256$k Gaussians as our model. \emph{nRFGCA} and \emph{Ours w/o latent} have $27.82$M trainable parameters, while \emph{Ours} and \emph{Ours w/o synth} have $28.05$M. %
The difference comes from the additional input channels in the layer where the appearance latent is concatenated ($0.09$M) and from the appearance encoder ($0.14$M, not needed at test time).

We use expression codes from $34$ held-out real conversational sequences to drive the avatar decoder, and evaluate the lip sync compared to the driving videos. Each sequence is a different subject that appears in neither the dome nor synthetic training data, so the evaluation tests how well the avatar decoder generalizes to unseen expression codes of unseen subjects. We use the following metrics: \textbf{LSE-C} and \textbf{LSE-D}~\cite{chung2016syncnet,prajwal2020wav2lip}, \textbf{corr}, and \textbf{Closure F1}. The last two are computed based on the normalized inner-lip contour area, using speech frames only. \textbf{corr} measures the Pearson correlation of that area between rendering and ground truth, after removing low-frequency components (below ${\sim}$\qty{3}{\hertz}) so that it reads syllable-rate articulation. \textbf{Closure F1} scores the rendering's closed-mouth frames against the ground truth's, penalizing both missed closures and closures at the wrong moment. In short, \textbf{corr} measures \emph{when} the mouth moves and \textbf{Closure F1} measures whether the mouth is closed when it is supposed to.

\tableref{tab:decoder:lipsync} shows the quantitative comparison on lip sync. Since the ground truth contains different subjects from the renderings, we read the numbers comparatively. Our model outperforms \emph{nRFGCA} on all four metrics; Closure F1 rises from $0.697$ to $0.771$, by recovering lip closures that \emph{nRFGCA} misses. Comparing \emph{Ours} against \emph{Ours w/o synth} and \emph{Ours w/o latent} shows that synthetic augmentation accounts for most of the lip sync gain, improving every metric consistently. %
The appearance latent is intended for body appearance, which these lip-sync metrics do not evaluate; its lip-sync scores remain close to those of the model without the latent.

\figref{fig:decoder:qual} illustrates where the margin comes from. Each row shows a different failure of \emph{nRFGCA}: it under-opens a wide vowel (top), leaves the mouth open where the source has closed it (middle), and holds the wrong mouth state mid-utterance (bottom). \emph{Ours} follows the source's lip shape and face expression more closely.

\begin{figure}[!t]
  \centering
  \includegraphics[width=\linewidth]{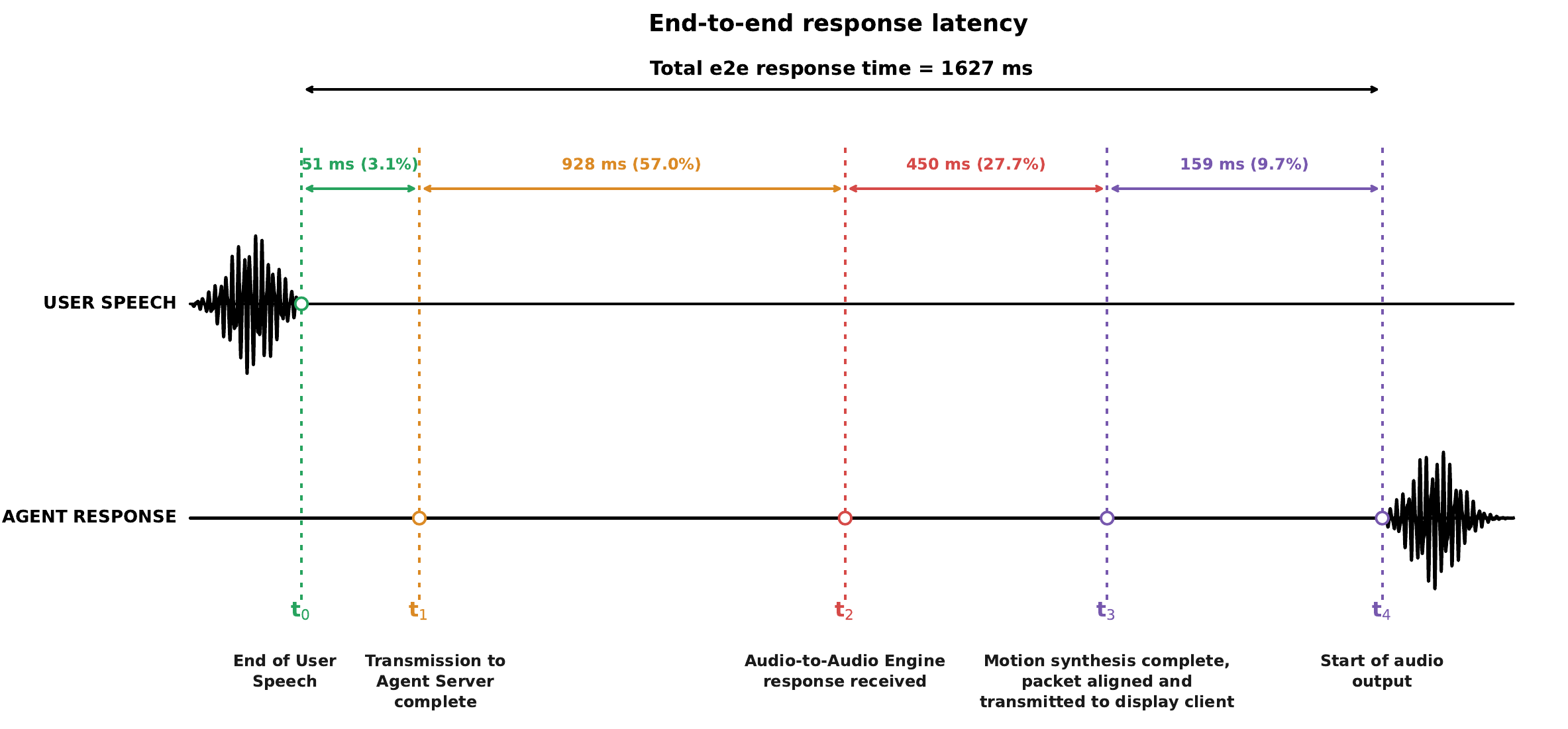}
  \caption{Pipeline timing diagram with phase-wise latency breakdown. $t_4$ marks the display-client audio callback, before headset playback.}
  \label{fig:live_system:timing}
\end{figure}

\subsection{Live System}

\begin{table*}[t]
\centering
\setlength{\tabcolsep}{12pt}
\renewcommand{\arraystretch}{1.15}
\begin{tabularx}{\linewidth}{@{}lrrrrrr@{}}
\toprule
\textbf{Phase} & $n$ & min & p50 & mean & p90 & max \\
\midrule
$t_0\to t_1$ & 31 & 42.9 & 51.1 & 50.8 & 57.6 & 60.1 \\
$t_1\to t_2$ & 31 & 796.1 & 928.0 & 924.6 & 994.1 & 1058.4 \\
$t_2\to t_3$ & 31 & 410.1 & 450.4 & 460.2 & 522.1 & 581.5 \\
\quad $\subset\ t_2\to t_3$ \textit{(Audio encoding + face motion model inference)} & 31 & 181.3 & 334.2 & 323.7 & 408.6 & 492.8 \\
\quad $\subset\ t_2\to t_3$ \textit{(Body/face code sync + frame assembly)} & 31 & 1.0 & 1.5 & 1.7 & 2.4 & 4.3 \\
\quad $\subset\ t_2\to t_3$ \textit{(Output pacing)} & 31 & 17.8 & 130.7 & 134.5 & 222.3 & 248.4 \\
$t_3\to t_4$ & 31 & 86.7 & 158.6 & 179.3 & 267.0 & 434.3 \\
\quad $\subset\ t_3\to t_4$ \textit{(Network downlink)} & 31 & 42.3 & 49.1 & 50.3 & 57.1 & 64.4 \\
\quad $\subset\ t_3\to t_4$ \textit{(Receive to audio buffer enqueue)} & 31 & 6.5 & 16.0 & 18.0 & 26.0 & 54.2 \\
\quad $\subset\ t_3\to t_4$ \textit{(Audio playback buffer wait)} & 31 & 25.4 & 88.5 & 111.0 & 205.6 & 358.6 \\
\midrule
Total ($t_0\to t_4$) & 31 & 1397.9 & 1626.9 & 1622.0 & 1724.7 & 1841.4 \\
\bottomrule
\end{tabularx}
\caption{Distribution of each phase and its components over $n=31$ turns of a \qty{30}{\minute} session (ms; nearest-rank percentiles; $\subset$ nested). Network directions are symmetric RTT/2 estimates from the nearest per-trial echo.}
\label{tab:live_system:e2e-latency-dist}
\end{table*}

\begin{table*}[t]
\caption{End-to-end response latency over a \qty{30}{\minute} looped-input session (31 turns; $t_0$--$t_4$ as in \figref{fig:live_system:timing}). Median $t_4-t_0 = \qty{1627}{\milli\second}$ ends at the display-client audio callback before headset playback ($t_1\!\rightarrow\!t_2 \approx \qty{57}{\percent}$). Indented rows are principal components (separate medians); total is measured per turn.}
\label{tab:live_system:e2e-latency}
\setlength{\tabcolsep}{5pt}
\renewcommand{\arraystretch}{1.15}
\begin{tabularx}{\linewidth}{@{}lrrX@{}}
\toprule
Phase & Dur. & Share & Pipeline stages \\
\midrule
$t_0\to t_1$ & 51.1 ms & 3.1\% & Display client send buffering; network uplink estimate (symmetric RTT/2). \\
$t_1\to t_2$ & 928.0 ms & 57.0\% & Reframing and sending user audio from agent server to the audio-to-audio engine; end-of-turn detection (VAD); ASR-LLM-TTS response; dyadic frame assembly; first-response hand-off to the pipeline. \\
$t_2\to t_3$ & 450.4 ms & 27.7\% & Motion synthesis, packet alignment, agent response frame assembly and transmission. \\
\quad $\subset\ t_2\to t_3$ & 334.2 ms & (20.5\%) & Real-time drain to the face motion model, buffering, and scheduling, including \qty{240}{\milli\second} of input for 5 expression frames plus 1 lookahead frame; steady-state inference median is \qty{96}{\milli\second}. \\
\quad $\subset\ t_2\to t_3$ & 130.7 ms & (8.0\%) & Alignment of agent audio and face motion with body motion, and transmission to display client. \\
$t_3\to t_4$ & 158.6 ms & 9.7\% & Network downlink, display client ingestion and playback buffer wait to callback sample. \\
\quad $\subset\ t_3\to t_4$ & 49.1 ms & (3.0\%) & Display client--agent server estimate (symmetric RTT/2). \\
\quad $\subset\ t_3\to t_4$ & 16.0 ms & (1.0\%) & Display client packet receive to first response audio sample enqueue. \\
\quad $\subset\ t_3\to t_4$ & 88.5 ms & (5.4\%) & Enqueue to callback. \\
\midrule
Total $t_0\to t_4$ & 1626.9 ms & 100\% & Per response total. \\
\bottomrule
\end{tabularx}
\end{table*}

Semantic response duration, from looped user-speech end to the display-client audio callback before headset delivery, is broken down in \figref{fig:live_system:timing}, with phase distributions in \tableref{tab:live_system:e2e-latency-dist} and stages in \tableref{tab:live_system:e2e-latency}. Measurements used \figref{fig:codec-agent-server-pipeline}: one \qty{80}{\giga\byte} NVIDIA A100 each for face and body motion, one \qty{141}{\giga\byte} NVIDIA H200 each for VAD/ASR, LLM, and TTS, and an NVIDIA RTX PRO 6000 Blackwell for the display client.

\section{Limitations and Future Work}
\label{sec:limitations}
Clear gaps remain to a human partner. Median latency to the display-client audio callback is \qty{1.6}{\second} (\tableref{tab:live_system:e2e-latency}), eight times the \qty{200}{\milli\second} human turn gap~\cite{stivers2009universals} before headset playback. Our wrapper supports barge-in, but the ASR--LLM--TTS cascade takes turns, precluding backchannels, overlap, or vocal affect (laughter, singing); our Realtime-compatible interface lets a learned full-duplex model~\cite{chen2025fullduplexsurvey} drop in. Body motion has a nominal \qty{400}{\milli\second} offset without headset sync checks, and each agent uses a dome capture and six GPUs. Naturalness fell below the midpoint (\tableref{tab:results:intro:mean}), body motion has higher jerk than capture (\tableref{tab:body-motion-model-abl-lookahead}), and some called it ``uncanny''. Lacking eye gaze, the agent only turns its head and torso; render-time IK adds low-latency tracking, yet locking head direction felt ``a bit too much'', lowering comfort below proxemics. Ideal gaze control would pair IK-speed head and eye control with a generative policy that averts and re-engages gaze, plus hair and cloth dynamics. Evaluations use automatic TTS metrics (with voice mining), a separate face model, internal body ablations, and a 20-participant study (\qty{2}{\minute} cap, \textit{Audio-only} first) underpowered for 2D or animated-3D gaps (\tableref{tab:nemenyi}).

The cascade is visually blind and speech-to-motion only: it cannot see gestures, shake its head instead of speaking, act on ``raise your hand'', or keep memory and tools, motivating a joint model from user audio, video, and 3D pose to speech and motion. Progress can be measured via an \emph{Embodied Turing Test}~\cite{turing1950computing} (unlike~\cite{zador2023catalyzing}): whether VR users tell a Codec Agent from a person driving the same Codec Avatar; outside it, agents must disclose they are AI and obtain consent.

\section{Conclusion}
We presented \textbf{I, ERICA}, placing a photorealistic, full-body Codec Agent in a VR user's 3D space at \qty{120}{\hertz} on a standalone headset. Co-designing diffusion TTS, block-causal face synthesis, proxemic body motion, and avatar decoding yields strong benchmarks, better lip closure, and majority preference for spatial embodiment, with latency, gaze, and multimodal agency ahead.

\section*{Acknowledgments}

We thank Claire McLean, Angelina Mitchell, Steven Krenn, and Tristan Swartz for their contributions to our user study, Stuart Anderson to our audio-to-audio engine, and Tyler Bobik and Joe Shanahan to our live system.

\clearpage
\bibliographystyle{ACM-Reference-Format}
\bibliography{bibliography}

\clearpage
\appendix

\section{End-to-End User Study}
\label{app:end-to-end-user-study}

\subsection{Participant Background}
\begin{figure*}[p]

  \centering
  \captionsetup[subfigure]{justification=centering, margin=18pt}
  \def\userstudycaptionbalance{\leftskip=0pt plus 3em\rightskip=0pt plus 3em\parfillskip=0pt\spaceskip=\fontdimen2\font
    \xspaceskip=\fontdimen2\font\tolerance=9999\hyphenpenalty=10000\exhyphenpenalty=10000\relax}
  \def\userstudycaptionspace{\spaceskip=\fontdimen2\font\xspaceskip=\fontdimen2\font\relax}
  \pgfplotsset{user study/.style={ybar, scale only axis, width=0.9\linewidth, height={(\textheight-3*68pt-87pt)/3}, clip=false,
    extra description/.code={\path (axis description cs:0,0) ++(0pt,-30pt);},
    bar width=0.7, enlarge x limits={abs=0.5}, ymin=0, ymax=115, ytick={0,20,...,100}, ylabel={Respondents (\%)},
    axis lines*=left, tick pos=left, ymajorgrids, major grid style={draw=black!15}, xtick style={draw=none},
    tick label style={font=\scriptsize}, label style={font=\scriptsize},
    x tick label style={align=center, execute at begin node={\hyphenpenalty=10000}},
    xlabel style={align=center, text width=0.9\linewidth}, nodes near coords, point meta=explicit symbolic,
    every node near coord/.append style={font=\tiny}, legend image code/.code={\fill[##1] (0cm,-0.1cm) rectangle (0.6cm,0.1cm);},
    legend columns=-1,
    legend style={draw=none, font=\scriptsize, /tikz/every even column/.append style={column sep=0.8em}}}}
  \begin{subfigure}[t]{0.48\linewidth}
    \raggedleft
    \parbox[b][56pt][b]{0.9\linewidth}{\userstudycaptionspace\caption{\userstudycaptionbalance Which statement best describes your experience with avatars?\\\textit{Note: An avatar is a 2D or 3D digital representation of a person typically used on social media or games.}}\label{fig:participant-background:avatars}}\par
    \begin{tikzpicture}[trim axis left, trim axis right]
      \begin{axis}[user study, xtick={0,1,2,3}, xticklabels={{I have never experienced avatars.},{I have very minimal experience with avatars.},{I have some experience with avatars.},{I have a lot of experience with avatars.}}, x tick label style={text width=0.203\linewidth}]
        \addplot[fill={rgb,255:red,139;green,125;blue,190}, draw=none] coordinates {(0,5.0) [1] (1,15.0) [3] (2,45.0) [9] (3,35.0) [7]};
      \end{axis}
    \end{tikzpicture}
  \end{subfigure}\hspace{0.04\linewidth minus 1pt}%
  \begin{subfigure}[t]{0.48\linewidth}
    \raggedleft
    \parbox[b][56pt][b]{0.9\linewidth}{\userstudycaptionspace\caption{\userstudycaptionbalance Which statement best describes your experience with chatbots?\\\textit{Note: A chatbot or agent is a computer-generated character that you can chat with, typically with some form of embodiment.}}\label{fig:participant-background:chatbots}}\par
    \begin{tikzpicture}[trim axis left, trim axis right]
      \begin{axis}[user study, xtick={0,1,2,3}, xticklabels={{I have never experienced chatbots.},{I have very minimal experience with chatbots.},{I have some experience with chatbots.},{I have a lot of experience with chatbots.}}, x tick label style={text width=0.203\linewidth}]
        \addplot[fill={rgb,255:red,139;green,125;blue,190}, draw=none] coordinates {(0,5.0) [1] (1,25.0) [5] (2,35.0) [7] (3,35.0) [7]};
      \end{axis}
    \end{tikzpicture}
  \end{subfigure}

  \medskip
  \begin{subfigure}[t]{0.48\linewidth}
    \raggedleft
    \parbox[b][26pt][b]{0.9\linewidth}{\userstudycaptionspace\caption{\userstudycaptionbalance How often do you use a VR headset?}\label{fig:participant-background:headset-use}}\par
    \begin{tikzpicture}[trim axis left, trim axis right]
      \begin{axis}[user study, xtick={0,1,2,3,4,5}, xticklabels={{Never},{Once per month or less},{A couple times per month},{Once a week},{A few times a week},{Every day}}, x tick label style={text width=0.135\linewidth}]
        \addplot[fill={rgb,255:red,139;green,125;blue,190}, draw=none] coordinates {(0,20.0) [4] (1,25.0) [5] (2,40.0) [8] (3,5.0) [1] (4,10.0) [2] (5,0.0) [0]};
      \end{axis}
    \end{tikzpicture}
  \end{subfigure}\hspace{0.04\linewidth minus 1pt}%
  \begin{subfigure}[t]{0.48\linewidth}
    \raggedleft
    \parbox[b][26pt][b]{0.9\linewidth}{\userstudycaptionspace\caption{\userstudycaptionbalance How often do you use VR apps that use an avatar to represent you?}\label{fig:participant-background:avatar-app-use}}\par
    \begin{tikzpicture}[trim axis left, trim axis right]
      \begin{axis}[user study, xtick={0,1,2,3,4,5}, xticklabels={{Never},{Once per month or less},{A couple times per month},{Once a week},{A few times a week},{Every day}}, x tick label style={text width=0.135\linewidth}]
        \addplot[fill={rgb,255:red,139;green,125;blue,190}, draw=none] coordinates {(0,35.0) [7] (1,50.0) [10] (2,15.0) [3] (3,0.0) [0] (4,0.0) [0] (5,0.0) [0]};
      \end{axis}
    \end{tikzpicture}
  \end{subfigure}

  \medskip
  \begin{subfigure}[t]{0.48\linewidth}
    \raggedleft
    \parbox[b][26pt][b]{0.9\linewidth}{\userstudycaptionspace\caption{\userstudycaptionbalance Which statement best describes your experience with today's virtual reality (VR) technology?}\label{fig:participant-background:vr-experience}}\par
    \begin{tikzpicture}[trim axis left, trim axis right]
      \begin{axis}[user study, xtick={0,1,2,3,4}, xticklabels={{I have never used Virtual Reality technology.},{I have very minimal experience with Virtual Reality technology (e.g., did a demo).},{I have some experience with Virtual Reality technology (e.g., tried a friend's headset)},{I have a lot of experience with Virtual Reality technology, but do not own a VR headset.},{I have a lot of experience with Virtual Reality technology and I own and use a VR headset.}}, x tick label style={text width=0.162\linewidth}, extra description/.code={\path (axis description cs:0,0) ++(0pt,-66pt);}]
        \addplot[fill={rgb,255:red,139;green,125;blue,190}, draw=none] coordinates {(0,0.0) [0] (1,15.0) [3] (2,25.0) [5] (3,20.0) [4] (4,40.0) [8]};
      \end{axis}
    \end{tikzpicture}
  \end{subfigure}\hspace{0.04\linewidth minus 1pt}%
  \begin{subfigure}[t]{0.48\linewidth}
    \raggedleft
    \parbox[b][26pt][b]{0.9\linewidth}{\userstudycaptionspace\caption{\userstudycaptionbalance Do you currently use any of the following social VR applications? (Select all that apply)}\label{fig:participant-background:social-vr-apps}}\par
    \begin{tikzpicture}[trim axis left, trim axis right]
      \begin{axis}[user study, xtick={0,1,2,3,4}, xticklabels={{None},{Horizon Worlds},{VR Chat},{Rec Room},{Other}}, x tick label style={text width=0.162\linewidth}]
        \addplot[fill={rgb,255:red,139;green,125;blue,190}, draw=none] coordinates {(0,70.0) [14] (1,30.0) [6] (2,10.0) [2] (3,10.0) [2] (4,0.0) [0]};
      \end{axis}
    \end{tikzpicture}
  \end{subfigure}
  \caption{Demographics results from the 20 user study participants. Participants were selected based solely on their availability, and span a range of expertise and experience with technologies relevant to our work, such as VR, avatars, and chatbots. The plots above indicate the questions and options exactly as presented to the participants. For the question in \figref{fig:participant-background:social-vr-apps}, participants were additionally allowed to enter a free-form ``Other'' option, but none did.}
  \label{fig:participant-background}
\end{figure*}
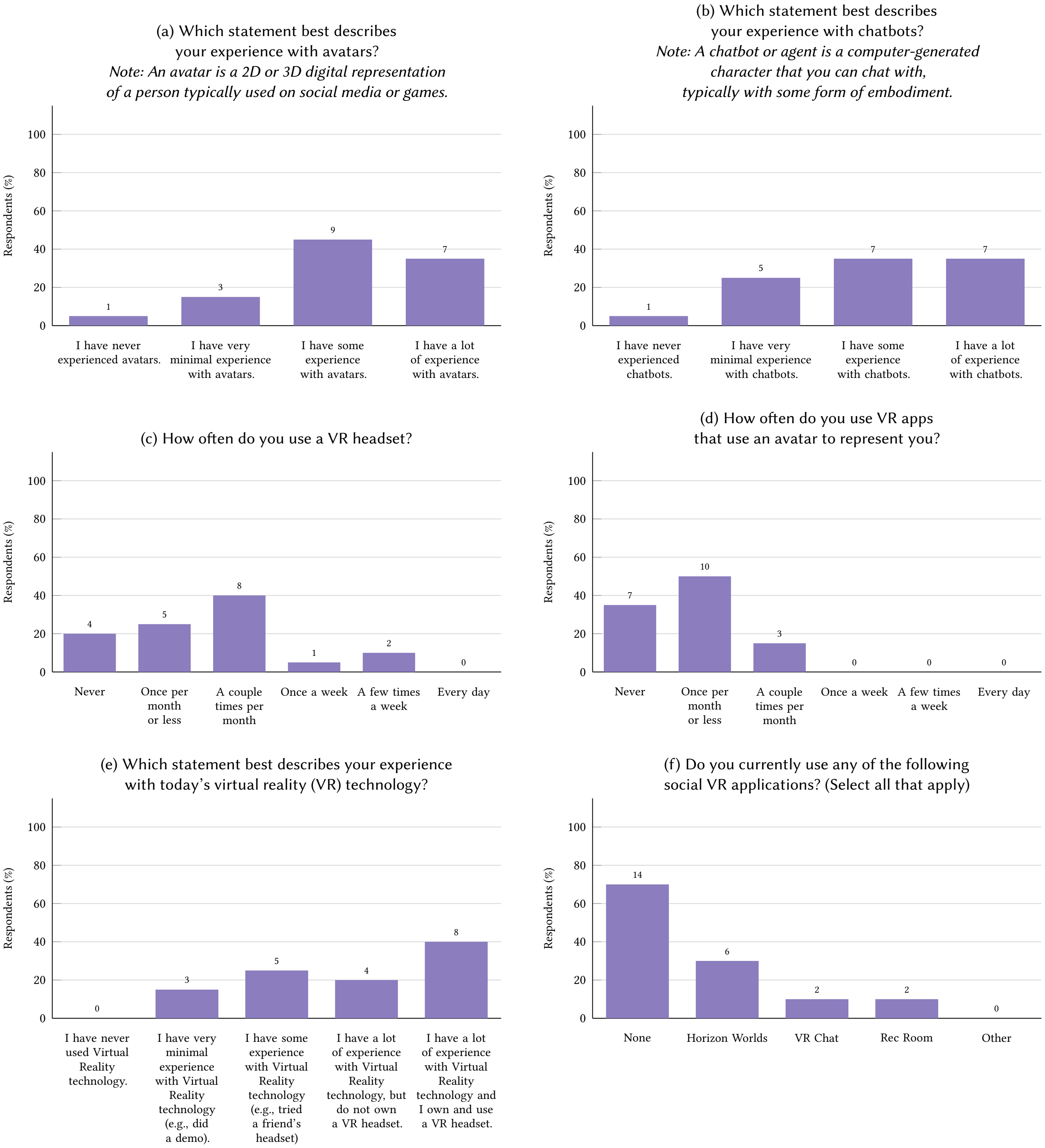

The results of the demographics questionnaire taken at the beginning of the study are shown in \figref{fig:participant-background}. The 20 study participants span a range of experience and expertise, and were chosen solely based on availability. No participant was directly affiliated with this work -- participants are neither authors nor listed in the acknowledgments. No participant had previously seen any version of the system as shown in the user study, though one participant had previously seen a substantially earlier version multiple months before their participation in the user study.

\subsection{Per-Axis Ratings}
Throughout the study, after experiencing each ablated version, the participants provided per-axis ratings on a 5-point scale. Aggregated results from these ratings are presented in \tableref{tab:results:intro:mean}, and a complete distribution is presented in \figref{fig:study-results}. 

\input{figures/study_results}

\begin{table}[H]
\centering\small
\setlength{\tabcolsep}{3.5pt}
\caption{\textbf{Pairwise Nemenyi comparisons of preference rankings.} Mean preference ranks across the six agent representations ($N = 20$; 1 = most preferred). Values below the diagonal show the absolute difference in mean rank between each pair. Bold values with asterisks remain significant after Nemenyi correction for all 15 pairwise comparisons: $^{*}p<.05$, $^{**}p<.01$, $^{***}p<.001$. Critical difference (CD) $= 1.69$ ($k = 6$, $\alpha = .05$). Omnibus Friedman test: $\chi^2(5, N = 20) = 25.77$, $p < .001$, Kendall's $W = .26$.}
\label{tab:nemenyi}
\begin{tabular}{@{}lcccccc@{}}
\toprule
\textbf{Condition} & \textbf{Mean rank} & \textbf{1} & \textbf{2} & \textbf{3} & \textbf{4} & \textbf{5} \\
\midrule
1.~Audio-only & 4.55 & -- & & & & \\
2.~2D & 3.45 & 1.10 & -- & & & \\
3.~Head & 4.45 & 0.10 & 1.00 & -- & & \\
4.~Head+Body & 3.70 & 0.85 & 0.25 & 0.75 & -- & \\
5.~H+B+P & 2.70 & \textbf{1.85}$^{*}$ & 0.75 & \textbf{1.75}$^{*}$ & 1.00 & -- \\
6.~H+B+P+IK & 2.15 & \textbf{2.40}$^{***}$ & 1.30 & \textbf{2.30}$^{**}$ & 1.55 & 0.55 \\
\bottomrule
\end{tabular}
\end{table}

\section{Audio-to-Audio Engine}
\label{app:audio-model}

\label{app:audio-audio}

This section provides additional implementation details of the audio-to-audio engine described in \secref{sec:audio-audio}.

\subsection{Diffusion Head Architecture}

The diffusion head contains four attention-free, adaLN-modulated SwiGLU blocks with a hidden width of 768. It generates a 512-dimensional continuous acoustic component of Mimi, conditioned on the 2048-dimensional causal backbone hidden state and the 512-dimensional semantic latent predicted by the backbone.

\subsection{Voice Control} The pre-trained CSM backbone supported voice control through in-context learning. Our TTS model instead opts for explicit voice control through reference audio prompting and single-speaker LoRA post-training, and our final results use a combination of the two. In future work, we plan to explore learnable speaker embedding tokens for controlling speaker identity, which would free reference audio prompting to support emotion control through a RAG-based pipeline. %

\subsection{Real-time Inference}

Behind its OpenAI Realtime API-compatible interface, the real-time system runs ASR on user audio, text generation, and speech synthesis as independently scheduled stages connected by per-turn FIFO queues. Internally, it transports continuous
\qty{24}{\kilo\hertz} input and output PCM in \qty{50}{\milli\second} blocks. An output buffer decouples this cadence from the TTS model's \qty{80}{\milli\second} (\qty{12.5}{\hertz}) Mimi generation. On the server-side Silero VAD~\cite{silero2024vad} determines speech chunks and turn boundaries, and broadcasts interruption events directly
to the text and speech generators. When VAD detects renewed user speech, the server flushes buffered output audio without waiting for cancellation to propagate upstream.

We use Whisper large-v3~\cite{radford2023robust} for user-speech recognition. Incoming \qty{24}{\kilo\hertz} audio is downsampled to \qty{16}{\kilo\hertz}, and each VAD-delimited segment is transcribed once and appended to a turn-level transcript cache. At the end of the turn, we concatenate the cached segment transcripts rather than a second ASR pass over the full utterance. We require segments to contain at least \qty{1}{\second} of audio and remove leading and trailing silence before transcription, reducing hallucinations from short, mostly padded Whisper inputs.

At a provisional end of turn, a warmed Llama-3.1-8B-Instruct model~\cite{grattafiori2024llama3} receives the accumulated transcript and conversation history. Text generation begins speculatively and is streamed through the same prosodic chunker used to construct training sub-turns. Completed clauses are submitted to the TTS model, overlapping language generation with speech synthesis. If the user resumes speaking before the turn commits, the partial response is discarded while the ASR transcript cache is retained.

Lastly, for barge-in or user interruption, the LLM polls an interrupt signal at approximately one-token granularity and TTS polls once per Mimi frame, bounding server-side speech cancellation to approximately \qty{80}{\milli\second}. The output mixer flushes queued audio and applies an approximately \qty{15}{\milli\second} fade. The client playback buffer determines the remaining perceived delay.

\subsection{Serving Latency}

\tableref{tab:serving_configuration} compares the serving latency of our TTS model against CSM and the deployed Voxtral TTS system, with all latencies measured on NVIDIA H200 GPUs. \textbf{First-token latency (FTL)} is the wall-clock time from entry into the model's generation call to completion of its first acoustic token. For our TTS model, this token is one \qty{80}{\milli\second} Mimi latent frame. FTL excludes subsequent codec buffering, network transport, and client playback. \textbf{Real-time factor (RTF)} is the total generation wall time divided by the duration of the generated waveform. Thus, an RTF below 1 indicates faster-than-real-time synthesis. With CUDA-graph denoising, a compiled backbone with a preallocated KV cache, and parallelization of conditional/unconditional guidance, our TTS model reaches an FTL of \qty{26.2}{\milli\second}, on par with CSM under CUDA graph (\qty{25.8}{\milli\second}), while halving CSM's RTF ($0.23$ vs.\ $0.46$). An RTF of $0.23$ corresponds to approximately $4.3\times$ real-time. The deployed Voxtral TTS system remains faster, with an FTL of \qty{8.7}{\milli\second} and an RTF of $0.11$.

\begin{table}[htbp]
    \centering
    \begin{tabular}{lrr}
        \toprule
        Model and serving configuration & FTL (ms) $\downarrow$ & RTF $\downarrow$ \\
        \midrule
        CSM, CUDA graph & 25.8 & 0.46 \\
        Voxtral TTS, deployed & 8.7 & 0.11 \\
        Ours, CUDA graph & 26.2 & 0.23 \\
        \bottomrule
    \end{tabular}
    \caption{First-token latency and real-time factor across model serving configurations, measured on NVIDIA H200 GPUs.}
    \label{tab:serving_configuration}
\end{table}

\subsection{DyadicSession API}
\label{app:dyadic-session}

\begin{figure}
    \centering
    \definecolor{figBackbone}{RGB}{251,230,163}
\definecolor{figOutline}{RGB}{89,89,89}
\definecolor{userAudio}{RGB}{226,168,38}
\definecolor{userText}{RGB}{196,84,62}
\definecolor{agentAudio}{RGB}{49,50,123}
\definecolor{agentText}{RGB}{52,150,165}
\colorlet{engineFill}{figBackbone!70}
\colorlet{systemFill}{figBackbone!25}
\pgfdeclarelayer{boxes}\pgfdeclarelayer{arrows}
\begin{tikzpicture}[
    x=1pt, y=1pt,
    font=\sffamily\fontsize{6}{5.6}\selectfont\lineskiplimit-100pt\relax,
    fixed lines/.style 2 args={execute at begin node={\rule{0pt}{#1}}, execute at end node={\rule[-#2]{0pt}{#2}}},
    text=figOutline,
    line cap=round,
    flow/.style={line width=0.7pt, -{Latex[length=3.6bp,width=2.6bp]}},
    uaud/.style={flow, draw=userAudio},
    utxt/.style={flow, draw=userText},
    aaud/.style={flow, draw=agentAudio},
    atxt/.style={flow, draw=agentText},
    chip/.style={draw=figOutline, line width=0.5pt, rounded corners=1mm, fill=white, align=center,
                 inner sep=0.8pt, minimum height=14pt, font=\sffamily\fontsize{6}{5.6}\selectfont\lineskiplimit-100pt\relax,
                 text height=3.94pt, text depth=0pt},
    node box/.style={draw=figOutline, line width=0.55pt, rounded corners=1.2mm},
    title/.style={anchor=north, align=center, inner sep=0pt, font=\sffamily\fontsize{6.5}{6.05}\selectfont\lineskiplimit-100pt\relax,
                  fixed lines={4.65pt}{1.57pt}},
    compute/.style={draw=figOutline, line width=0.65pt, dash pattern=on 1.6pt off 1.2pt, rounded corners=1.5mm},
    compute tab/.style={anchor=west, fill=systemFill, inner xsep=1.2pt, inner ysep=0pt,
                        font=\sffamily\itshape\fontsize{6}{5.6}\selectfont\lineskiplimit-100pt\relax, fixed lines={4.3pt}{1.45pt}},
    interface/.style={draw=figOutline, line width=0.55pt, rounded corners=1mm, fill=figOutline!12},
    interface label/.style={rotate=90, align=center, inner sep=0pt, font=\sffamily\fontsize{6}{5.6}\selectfont\lineskiplimit-100pt\relax,
                            fixed lines={4.3pt}{1.45pt}},
    data/.style={font=\sffamily\fontsize{5.5}{5.15}\selectfont\lineskiplimit-100pt\relax, align=center, inner xsep=0.8pt, inner ysep=0.5pt,
                 fixed lines={3.95pt}{1.33pt}},
    above arrow/.style={data, anchor=south},
    below arrow/.style={data, anchor=north},
    on arrow/.style={data, fill=#1, inner xsep=1.2pt, inner ysep=0.5pt},
    to bar/.style={shorten >=0.275pt},
]
\pgfsetlayers{boxes,arrows,main}
\def\Rone{98}\def\Rtwo{72}\def\Rthree{46}\def\Rfour{20}\def\Rout{59}
\def\DX{72}\def\CX{190}

\begin{pgfonlayer}{boxes}\draw[node box, fill=systemFill] (36,0) rectangle (240,139);\end{pgfonlayer}
\node[title] at (138,136) {Full-Duplex Conversation System};

\begin{pgfonlayer}{boxes}\draw[node box, fill=engineFill] (40,3) rectangle (104,123);\end{pgfonlayer}
\node[title] at (\DX,120) {Dyadic Session};
\node[chip, minimum width=40pt, text height=9.54pt, text depth=1.39pt] (silence) at (\DX,\Rout) {Silence\\Padding};
\node[chip, minimum width=40pt, text height=9.54pt, text depth=1.39pt] (interrupt) at (\DX,\Rfour) {Interruption\\Handling};

\begin{pgfonlayer}{boxes}\draw[compute] (126,3) rectangle (237,124); \node[compute tab] at (130,124) {Agent Speech Server (H200)};\end{pgfonlayer}
\begin{pgfonlayer}{boxes}\draw[node box, fill=engineFill] (129,6) rectangle (234,118);\end{pgfonlayer}
\node[title] at (\CX,115) {Realtime Chat};
\node[chip, minimum width=35pt, text depth=0.04pt] (vad) at (\CX,\Rone) {VAD};
\node[chip, minimum width=35pt, text depth=0.04pt] (asr) at (\CX,\Rtwo) {ASR};
\node[chip, minimum width=35pt, text depth=0.04pt] (llm) at (\CX,\Rthree) {LLM};
\node[chip, minimum width=35pt, text depth=0.04pt] (tts) at (\CX,\Rfour) {TTS};

\draw[interface] (107,6) rectangle (123,117);           \node[interface label] at (115,61.5) {OpenAI Realtime API-\\Compatible Web Interface};

\begin{pgfonlayer}{arrows}
\draw[uaud, to bar] (0,\Rone) -- (107,\Rone);           \node[above arrow] at (18,\Rone) {User Audio\\24 kHz};
\draw[uaud] (123,\Rone) -- (vad.west);                  \node[on arrow=engineFill] at (148,\Rone) {User Audio\\24 kHz};
\draw[uaud] (vad.south) -- (asr.north);                 \node[on arrow=engineFill] at (\CX,85) {User Turn};
\draw[utxt] (asr.south) -- (llm.north);                 \node[on arrow=engineFill] at (\CX,59) {User Text};

\draw[atxt] (llm.south) -- (tts.north);                 \node[on arrow=engineFill] at (\CX,33) {Agent Text};
\draw[aaud, to bar] (tts.west) -- (123,\Rfour);         \node[on arrow=engineFill] at (148,\Rfour) {Agent Audio\\24 kHz};
\draw[aaud] (107,\Rfour) -- (interrupt.east);
\draw[aaud] (interrupt.north) -- (silence.south);
\draw[aaud] (silence.west) -- (0,\Rout);                \node[below arrow] at (18,\Rout) {Agent Audio\\24 kHz\\12.5 Hz};
\end{pgfonlayer}
\end{tikzpicture}
    \caption{Dyadic audio server design: This shows the implementation details of the dyadic agent audio response server wrapped around the core ASR-LLM-TTS audio response synthesis engine. The dashed box is a compute resource and the gray bar is the network interface to it. As in \figref{fig:codec-agent-server-pipeline}, warm arrows carry user data and cool arrows carry agent data.}
    \label{fig:dyadic_audio_server_detailed}
\end{figure}
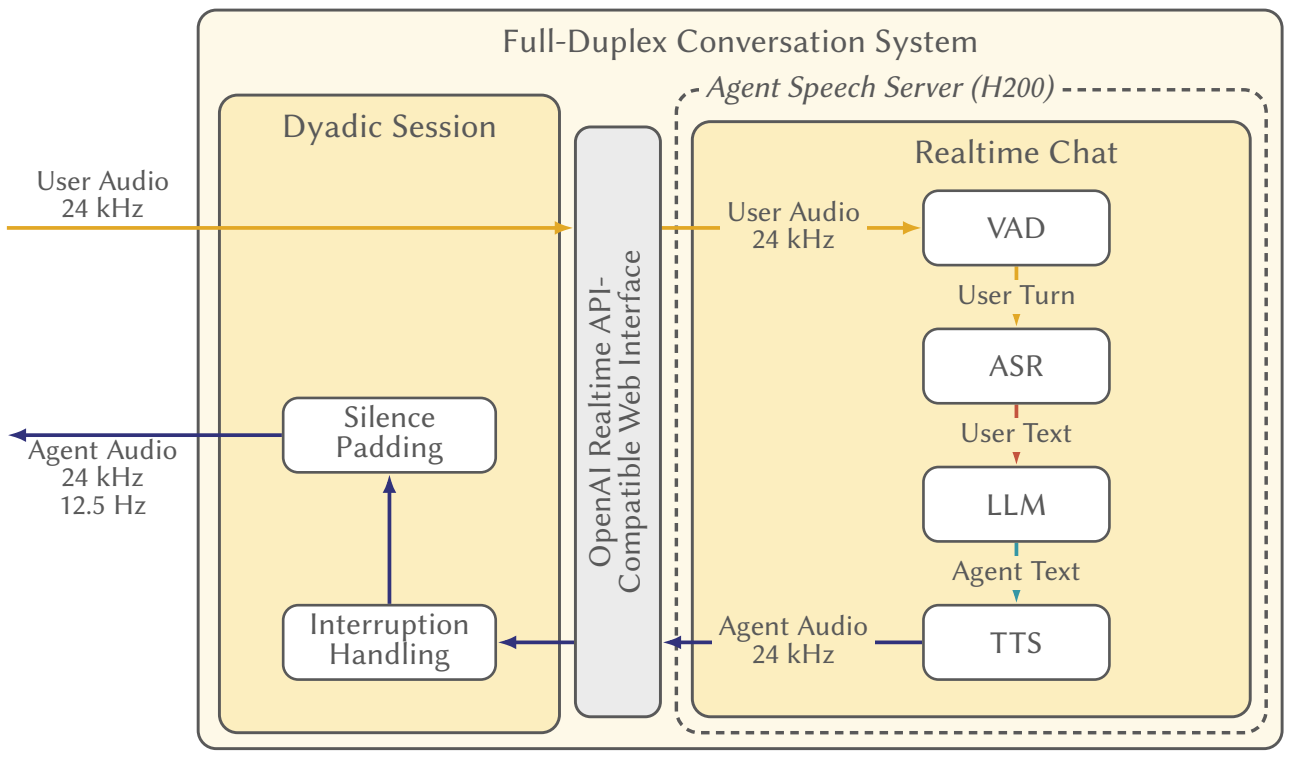

The engineered full-duplex conversation system described in \secref{sec:audio-audio} is actually implemented as a set of nested wrappers around the core ASR-LLM-TTS service (\textit{chat()} or Realtime Chat API). As seen in \figref{fig:dyadic_audio_server_detailed}, the purpose of this design is to surface an API (\textit{stream\_frames()}) that exposes an audio-in audio-out behavior providing the ability to pass an iterator over the collected and resampled user audio to this API, and iterating over the agent response audio returned from this API as a Generator. This DyadicSession API also implicitly handles returning silence for when no agent response is generated, enabling this real-time  audio response for the time-steps when the LLM does not generate any response (in listening mode), thereby spoofing a dyadic audio interface even if the voice server (Realtime Chat API) itself is not. In \figref{fig:codec-agent-server-pipeline}, the DyadicSession is part of the OpenAI Realtime API-compatible interface, so the rest of the system sees a dyadic audio-to-audio engine (\algref{alg:audio-engine}). This is needed for silent animation of the face and body with natural listening behavior. Additionally, the DyadicSession construction allows us to pre-emptively handle barge-in, by allowing us to place a VAD before the LLM component, truncating any in-flight unserviced packets; the \texttt{barge\_in\_active} latch in \algref{alg:audio-engine} clears on response completion, or once buffered audio drains or a new response begins. We have also exposed the ability to configure the DyadicSession API with different VAD models and the ability to transmit back the LLM transcripts for the agent audio returned. The pacing of input and output frames, enabling the conversation to stay real-time, without a ballooning latency due to underruns or from excessive silence padding is handled at another abstraction layer, referred to as the DyadicCausalStream (\textit{dcs}) in \algref{alg:audio-engine}.

Our Realtime Chat API is written to be compatible with a remote chat session that supports OpenAI Realtime events, to support connection with other audio-to-audio engines that comply with the standard. Consequently, the audio-to-audio inference described in \secref{sec:audio-audio} is wrapped in a web server that emits and consumes these events. This is also usable as a standalone demo with a web-interface, but for the purpose of our pipeline, we set up an \texttt{ssh} tunnel to the service and connect to it from the DyadicSession as shown in \figref{fig:dyadic_audio_server_detailed}.

\subsection{System Prompt Specification and Behavioral Tuning}
\label{app:system-prompt}
The agent's character is specified entirely in a system prompt supplied to the LLM component of the pipeline described in \secref{sec:audio-audio}. The language model has no channel to the rendering or motion stack, so this file is its only source of self-knowledge. The prompt grounds the agent in three classes of information. \emph{Self}: her name (Erica) and what it stands for, her clothing, her nature as a Codec Agent, and the capabilities and limitations that follow from it. \emph{Environment}: the visually salient properties of the virtual space, sufficient to answer participant questions about what they see. \emph{Study structure}: Erica is told that the participant experiences six back-to-back conditions in randomized order, that she is identical across all of them, and that she must not reveal the exact condition to the user. We tune this behavior with scripted prompt batteries that sweep verbosity, knowledge-check frequency, and question rate.

\subsection{Voice Server Tuning}
The agent's voice is specified by a single conditioning WAV that the model emulates. Tone, inflection, prosody and other attributes are inherited from that file, but the fidelity of the inheritance varies sharply across files. Qualitatively, attributes that are stationary within the clip (mean $F_0$, spectral tilt, formant structure) transfer reliably; attributes the model must infer from one sample of the speaker's behavior (prosodic range, rhythm, breath) do not. 
Some conditioning files therefore cause the model to hallucinate voice features, in the limit drifting to a different voice entirely over a long generation.

We screen candidates on three measures: intelligibility (WER, Whisper-large-v3 \cite{radford2023robust}), quality (UTMOS \cite{saeki2022utmos}), and speaker similarity (WavLM-large \cite{chen2022wavlm} cosine against the conditioning file). 
Each is a per-utterance statistic while the failure we care about is across utterances. Classifier-free guidance \cite{cfg2022} scale trades identity adherence against naturalness, and its usable range is conditioning-file specific, so we sweep CFG scale and initial noise standard deviation per voice. The deployed demo voice uses 1.8.

\section{Body Motion Model}
\label{app:body-motion-model}

\subsection{Body Motion Representation}
\label{app:body-motion-model-representation}

MHR defines a skeleton with $127$ joints. The body parameter vector used by
the model has $249$ dimensions: $136$ for pose, $68$ for scale, and $45$ for
shape. Because the agent has a fixed identity, the body motion model predicts only pose and
root motion; skeletal scale and shape remain fixed. During preprocessing, identity-dependent skeletal scale is removed by setting scale parameters to zero, and root translations are rescaled by the ratio of canonical to subject rest-pose leg height. This reduces the risk that the generator
associates motion patterns with the proportions of individual
training subjects.

We use a deliberately redundant motion feature. Let
$\boldsymbol{\theta}_t$ denote the MHR pose parameters at time $t$, and let
forward kinematics produce a world-space rigid transform
$\mathbf{G}_{t,j}\in\mathrm{SE}(3)$ for every body joint $j$. We construct a
local reference transform from the floor-projected root,
\begin{equation}
  \mathbf{T}_t = \Pi_{\mathrm{floor}}(\mathbf{G}_{t,\mathrm{root}}),
\end{equation}
where $\Pi_{\mathrm{floor}}$ retains the ground-plane translation and yaw while
removing root height, pitch, and roll. The local joint transforms are
\begin{equation}
  \overline{\mathbf{G}}_{t,j} = \mathbf{T}_t^{-1}\mathbf{G}_{t,j},
\end{equation}
and global displacement is represented by the relative transform between
successive reference frames,
\begin{equation}
  \Delta\mathbf{T}_t = \mathbf{T}_{t-1}^{-1}\mathbf{T}_t.
\end{equation}
Writing $\mathbf{p}_{t,j}$ for the translation component of
$\overline{\mathbf{G}}_{t,j}$, we encode the joint velocity by
the finite difference
$\mathbf{v}_{t,j}=\mathbf{p}_{t,j}-\mathbf{p}_{t-1,j}$.

Each hand is represented by $27$ raw articulation parameters. Directly
predicting these high-dimensional parameters causes the objective to place
disproportionate emphasis on finger motion and empirically degrades the quality
of the rest of the body. We therefore project each hand pose onto a learned PCA
basis and retain $16$ coefficients per hand, denoted by
$\mathbf{z}^{L}_t$ and $\mathbf{z}^{R}_t$.
The resulting per-frame motion feature is
\begin{equation}
  \mathbf{x}_t = \left[
    \boldsymbol{\theta}^{\mathrm{body}}_t,
    \{\mathbf{p}_{t,j}\}_{j\in\mathcal{J}},
    \{\mathbf{v}_{t,j}\}_{j\in\mathcal{J}},
    \psi(\Delta\mathbf{T}_t),
    \mathbf{z}^{L}_t,
    \mathbf{z}^{R}_t
  \right],
\end{equation}
where $\mathcal{J}$ is the selected set of body joints and $\psi$ encodes the
relative root translation and a continuous 6-D root
rotation~\cite{zhou2019continuity}. The same representation is used for both
the history window and the generated motion chunk. Predicting pose parameters
together with kinematic positions and velocities supplies complementary local
and global constraints, while the MHR parameter channels provide the final
renderable output.

\subsection{Implementation Details}
\label{app:body-motion-model-implementation}

\begin{figure*}
    \centering
    \resizebox{\linewidth}{!}{\input{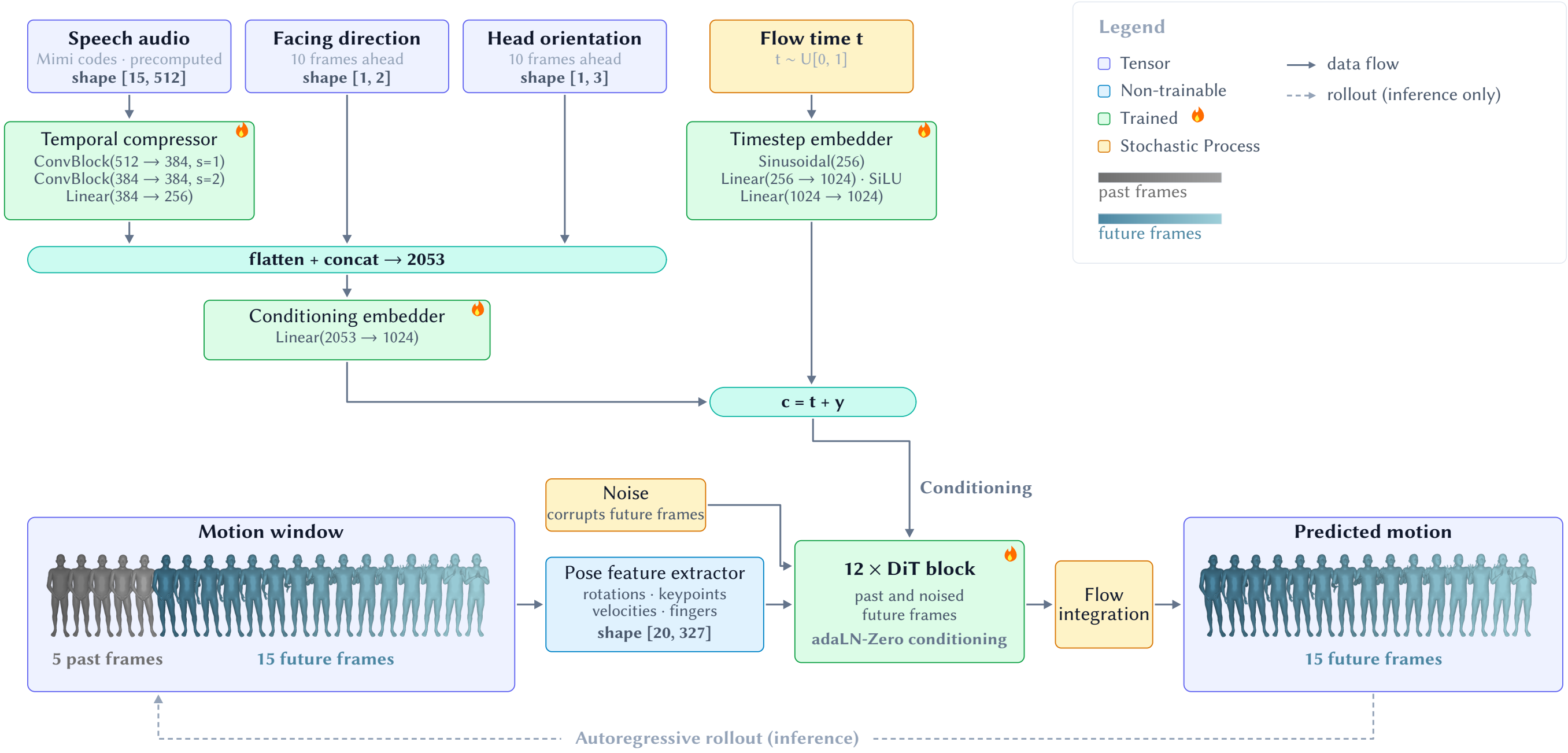}}
    \caption{The body motion model uses a DiT backbone. Conditioning inputs are concatenated, embedded, and then passed into the backbone using adaptive layer normalization.}
    \label{fig:body-motion-architecture}
\end{figure*}

The DiT backbone~(\figref{fig:body-motion-architecture}) contains $12$ transformer blocks with hidden dimension $1024$
and $8$ attention heads. We train flow matching with a smooth-$L_1$ loss
($\beta=0.05$). We train for \num{2000000} steps using AdamW with a
global batch size of \num{4096} motion windows across \num{16} GPUs. We use a cosine learning rate schedule that ramps from
$10^{-4}$ to $10^{-5}$; we use zero weight decay and
clip the gradient norm to $1$. Training uses automatic mixed precision and
random mirroring augmentation.

At inference time, we integrate
the learned flow with a \num{25}-step Euler solver and apply classifier-free
guidance with scale \num{2.0}.  A na\"ive eager-mode implementation takes \qty{551}{\milli\second} to generate each 15-frame chunk (25 Euler steps plus audio feature extraction) on an NVIDIA A100. Compiling the denoiser and capturing a single Euler step as a CUDA graph~\cite{nvidiascuda} to remove kernel-launch overhead reduces this to \qty{135}{\milli\second}. Enabling TF32 tensor cores brings it to \qty{102}{\milli\second}, and batching the conditional and unconditional passes used for classifier-free guidance into one forward pass brings it to \qty{71}{\milli\second}, or \qty{4.7}{\milli\second} per output frame, of which \qty{39}{\milli\second} is denoising.

\subsection{Ablation Studies}
\label{app:body-motion-model-ablations}

We explore several design decisions in the motion model, and evaluate generated motions using four metrics. 
\begin{itemize}
    \item \textbf{Motion FID.} Following Fr\'echet-based
motion evaluation, we compute motion
FID~\cite{heusel2017gans,guo2022generating} by encoding ground-truth (GT) and generated motions using a motion autoencoder (trained on the same training set as the motion model, without KL regularization), and
measuring the Fr\'echet distance between Gaussian approximations to their
latent feature distributions. Lower FID indicates closer agreement. 
\item \textbf{Gesturing during silence.} This measures the fraction of sustained silent
frames in which either wrist exceeds a translational or angular speed
threshold in the root coordinate frame. Silence is identified using
smoothed audio amplitude and a minimum duration. This measure approximates whether the model has learned to produce neutral positions when there is no audio driving signal.  
\item \textbf{Foot skating rate.}
    Following PRIMAL~\cite{primal2025}, this metric measures the fraction
    of frame intervals in which both foot joints are within 5\,cm of
    the floor and each moves horizontally faster than 15\,cm/s,
    averaged across sequences.
    \item \textbf{Jerk ratio.}
    Jerk is the third temporal derivative of joint position, estimated
    using finite differences. We report the ratio of mean predicted
    jerk magnitude to mean GT jerk magnitude for the wrists and root
    in world coordinates; a ratio of 1 indicates matching mean jerk
    magnitudes.
    \end{itemize}
\subsubsection{Audio Processing} The raw audio in the \embodydataset is noisy and contains some instances of audio bleed, where another participant's audio appears in the current participant's audio track. Processing the raw audio through a speech restoration model \cite{sidon2026} reduces spurious correlations in the training set and improves motion quality~(\tableref{tab:body-motion-model-abl-audio}).

\subsubsection{Proxemic Lookahead} The number of proxemic lookahead frames affects motion smoothness (\tableref{tab:body-motion-model-abl-lookahead}). A zero value substantially increases jerk, especially in the root. A high value produces over-smoothed motions that are more apparent during live demos. 

\subsubsection{Silence Embedding} Since the input audio tokens to the model do not explicitly encode silence, we explored using a separate silence token that indicates that the agent is not speaking. Using all zeros as the silence token increases FID and can be confused with a dropped-out conditioning signal~(\tableref{tab:body-motion-model-abl-silence}).

\subsubsection{History Perturbation} Drift is a well-known problem when running autoregressive models over long inference horizons. We find that perturbing the history conditioning signal using Gaussian noise lowers FID while increasing wrist and root jerk~(\tableref{tab:body-motion-model-abl-histnoise}).

\begin{table}[H]
\centering\small
\setlength{\tabcolsep}{3.3pt}
\caption{\textbf{Audio revoicing.} Training on revoiced audio improves motion quality, reducing movement during silence and better matching GT jerk.}
\label{tab:body-motion-model-abl-audio}
\begin{tabular}{@{}lrrrrr@{}}
\toprule
 & & \textbf{Gesturing} & \textbf{Foot} & \multicolumn{2}{c}{\textbf{Jerk} ($\times$GT, $\to$1.00)} \\
\cmidrule(l){5-6}
\textbf{Audio processing} & \textbf{FID}\,$\downarrow$ & \textbf{in silence} & \textbf{skating} & \textbf{wrist} & \textbf{root} \\
 & & $\to$GT & $\to$GT & \emph{abs.} & \emph{abs.} \\
\midrule
\emph{Ground truth} & -- & 0.721 & 0.0559 & 1.00 & 1.00 \\
\midrule
Raw & 1.133 & 0.750 & 0.0397 & 2.24 & 3.07 \\
Sidon-revoiced \emph{(base)} & 0.975 & 0.698 & 0.0495 & 2.05 & 3.00 \\

Sidon\,+\,Raw & 1.064 & 0.742 & 0.0440 & 2.35 & 3.69 \\
\bottomrule
\end{tabular}
\end{table}

\begin{table}[H]
\centering\small
\setlength{\tabcolsep}{3.5pt}
\caption{\textbf{Silence substitution.} This experiment varies the silence token used to indicate that the agent is not speaking.}
\label{tab:body-motion-model-abl-silence}
\begin{tabular}{@{}lrrrrr@{}}
\toprule
 & & \textbf{Gesturing} & \textbf{Foot} & \multicolumn{2}{c}{\textbf{Jerk} ($\times$GT, $\to$1.00)} \\
\cmidrule(l){5-6}
\textbf{Embedding type} & \textbf{FID}\,$\downarrow$ & \textbf{in silence} & \textbf{skating} & \textbf{wrist} & \textbf{root} \\
 & & $\to$GT & $\to$GT & \emph{abs.} & \emph{abs.} \\
\midrule
\emph{Ground truth} & -- & 0.721 & 0.0559 & 1.00 & 1.00 \\
\midrule
Learned \emph{(base)} & 0.975 & 0.698 & 0.0495 & 2.05 & 3.00 \\
Fixed random & 1.072 & 0.706 & 0.0499 & 1.96 & 2.67 \\
Zero & 1.061 & 0.697 & 0.0446 & 2.02 & 2.86 \\
\bottomrule
\end{tabular}
\end{table}

\begin{table}[H]
\centering\small
\setlength{\tabcolsep}{3.5pt}
\caption{\textbf{History perturbation.} Per-frame Gaussian noise added to the motion history during training.}
\label{tab:body-motion-model-abl-histnoise}
\begin{tabular}{@{}lrrrrr@{}}
\toprule
 & & \textbf{Gesturing} & \textbf{Foot} & \multicolumn{2}{c}{\textbf{Jerk} ($\times$GT, $\to$1.00)} \\
\cmidrule(l){5-6}
\textbf{$\sigma$} & \textbf{FID}\,$\downarrow$ & \textbf{in silence} & \textbf{skating} & \textbf{wrist} & \textbf{root} \\
 & & $\to$GT & $\to$GT & \emph{abs.} & \emph{abs.} \\
\midrule
\emph{Ground truth} & -- & 0.721 & 0.0559 & 1.00 & 1.00 \\
\midrule
0 & 1.429 & 0.681 & 0.0395 & 1.83 & 2.32 \\
0.1 \emph{(base)} & 0.975 & 0.698 & 0.0495 & 2.05 & 3.00 \\
0.5 & 1.180 & 0.684 & 0.0599 & 2.12 & 3.20 \\
\bottomrule
\end{tabular}
\end{table}

\section{Avatar Decoder}

\label{sec:decoder:impl}
Each avatar is trained on a dome capture with $265$--$442$ cameras and $77$k--$152$k frames. The training image resolution is $1152\times1332$ for multi-view dome data and $512\times912$ for synthetic renderings. Training minimizes a photometric objective: a masked $\ell_1$ term, a patch-based LPIPS term (weight $0.1$, $512^2$ patches, randomized cropping after $50$k iterations), and an $\ell_1$ alpha term against the foreground segmentation (weight $0.5$). Both image terms are up-weighted over a combined eye-and-mouth mask. Geometric regularizers constrain Gaussian scale (weight $1.0$ above a $0.002$ threshold) and positional displacement (annealed $100 \rightarrow 1$ over the first $10$k iterations). A disentanglement loss (weight $1.0$) keeps each driving signal confined to the region it should control --- expression to the face, pose and $z$ to the body. It re-decodes the frame with one input replaced by Gaussian noise, and penalizes in $\ell_1$ the resulting change in the region that input should not control. The expression and pose encoders are variational and are regularized by KL penalties of weight $10^{-4}$.

We optimize with AdamW under a warmup-free cosine schedule over $300$k iterations. Learning rates are set per module: $10^{-5}$ for the base Gaussian positions, $10^{-3}$ for their scales, rotations and opacities, $10^{-2}$ for their SH coefficients, $10^{-4}$ for the body branch's convolutional stack, $5\times10^{-4}$ for the layer that seeds it and for the face decoder, and $10^{-3}$ for the expression, pose and appearance encoders. All modules use weight decay $10^{-2}$, except the appearance encoder, which uses none. Training runs on $8$ H200 GPUs with an effective batch size of $64$, and takes approximately $2$ days. The avatar models are deployed with ONNX + TensorRT + Cudagraph. At $256$k Gaussians, the rendering speed is \qty{120}{fps} under $3136\times2208$ per-eye resolution in VR on an NVIDIA RTX PRO 6000 Blackwell GPU.
\section{Streaming Pipeline Interface}
\label{app:streaming-pipeline-interface}
The API description of our generic Python pipeline that can integrate with our agent server is outlined in \algref{alg:async-pipeline-interface}. The implementation of our end-to-end pipeline is described in \algref{alg:pipeline-stream}.

\begin{algorithm}[t]
\DontPrintSemicolon
\SetKwProg{Class}{class}{:}{end}
\SetKwProg{AsyncMethod}{async def}{:}{}
\Class{\texttt{AgentPipeline}}{
  \AsyncMethod{\texttt{load()}}{
    Load models and data; subclasses override.\;
  }
  \AsyncMethod{\texttt{warmup()}}{
    Run warm-up inference; subclasses override.\;
  }
  \AsyncMethod{\texttt{stream(input\_stream)}}{
    Process the asynchronous input stream and yield output messages.\;
  }
  \AsyncMethod{\texttt{unload()}}{
    Release resources acquired by \texttt{load()}.\;
    Run after a successful \texttt{load()}, even if \texttt{warmup()} or
    \texttt{stream()} later raises.\;
    Do not run when \texttt{load()} itself raises.\;
  }
}
\caption{Asynchronous interface implemented by real-time inference pipelines.}
\label{alg:async-pipeline-interface}
\end{algorithm}

\begin{algorithm}[t]
\DontPrintSemicolon
\SetKwProg{Class}{class}{:}{end}
\SetKwProg{Method}{def}{:}{}
\SetKwProg{Proc}{procedure}{:}{end}
\SetKw{Yield}{yield}
\SetKw{Spawn}{spawn}
\Class{\texttt{DyadicFaceBodyMotionPipeline}}{
  \Method{\texttt{stream(input\_stream)}}{
    Adopt the prefetched dyadic reader \tcp*{fresh chat per client}
    Reset per-session buffers \tcp*{face and body motion model workers stay warm}
    \Spawn input pump: forward this client's audio to the session\;
    \Spawn tick loop: owns all scheduling, writes to a bounded queue\;
    \While{\textnormal{batch} $\leftarrow$ \texttt{out\_queue.get()} \textnormal{is not} \textsc{none}}{
      \Yield \textnormal{from batch}; record the yielded-stage latency\;
    }
    \textbf{finally:} signal completion, drain the queue, join both threads, tear down this client's reader and prefetch the next.\;
  }
  \Proc{\texttt{tick\_loop()} \textnormal{--- fixed \qty{100}{\hertz}}}{
    \While{\textnormal{the input stream is open}}{
      Drain agent audio from the session into the pacing buffer\;
      \If{\textnormal{barge-in just latched} \textnormal{and a freeze mode is selected}}{
        Clear local audio/face buffers; reset body only in full freeze mode\;
        Reset the \qty{24}{\kilo\hertz}$\rightarrow$\qty{48}{\kilo\hertz} resampler\;
      }
      Drain the buffer to the face and body motion models at playback rate\;
      Collect body poses; collect face motion model expression codes\;
      \If{\textnormal{any face motion model output is buffered}}{
        Flush: upsample \qty{25}{\hertz}$\rightarrow$\qty{30}{\hertz}, resample \qty{24}{\kilo\hertz}$\rightarrow$\qty{48}{\kilo\hertz},
        pair each face code with one body pose\;
      }
      Apply the configured cancellation mode while barge-in is active; offer the batch to the queue\;
      Acknowledge emitted audio \tcp*{suppressed while muted}
      Sleep to the next tick boundary\;
    }
  }
}
\caption{Motion pipeline entry point. \texttt{stream()} owns session lifecycle
only; a fixed-rate tick loop on a separate thread owns orchestration, so
scheduling is decoupled from the rate at which the consumer pulls frames.}
\label{alg:pipeline-stream}
\end{algorithm}

\section{Streaming Configuration}
\label{app:streaming-config}

\tableref{tab:streaming-config} lists the streaming configuration used for the Codec Agent experience. The host ran on an NVIDIA RTX PRO 6000 Blackwell GPU; the Quest~3 ran a development build of the streaming client with MV-HEVC decoding enabled.

\begin{table}[tb]
\centering\small
\begin{tabular}{ll}
\toprule
Setting & Value \\
\midrule
Display and stream rate & \qty{120}{\hertz} \\
Headset FOV per eye & $94^\circ \times 96^\circ$ \\
FOV overfill (H $\times$ V, tangent) & $1.8 \times 1.55$ \\
Rendered FOV per eye & $\approx 124^\circ \times 119^\circ$ \\
Reprojection margin per side & H $\approx 14$--$17^\circ$, V $\approx 11$--$12^\circ$ \\
Render resolution per eye & $3136 \times 2208$ \\
Center pixel density & $\approx$\,\qty{13.7}{px/deg} \\
Encoded resolution per eye & $2080 \times 2208$ (AADT, Quest~3) \\
Codec & MV-HEVC (NVENC), one slice \\
Bitrate & \qty[per-mode=symbol]{113}{\mega\bit\per\second}, fixed \\
GOP length & 120 frames (\qty{1}{\second}) \\
Pose-prediction lookahead & \qty{50}{\milli\second} \\
Render alignment & \qty{68}{\milli\second} \\
Audio buffer & 480 frames (\qty{10}{\milli\second}) \\
\bottomrule
\end{tabular}
\caption{Streaming configuration used for the Codec Agent experience. Margins are asymmetric because the Quest~3 per-eye FOV is asymmetric (outer $54^\circ$, inner $40^\circ$, up $42^\circ$, down $54^\circ$).}
\label{tab:streaming-config}
\end{table}

\end{document}